\documentclass[aps,prl,twocolumn,letterpaper,superscriptaddress,showpacs,floatfix]{revtex4-2}
\usepackage[colorlinks,linkcolor=blue,anchorcolor=blue, citecolor=blue,urlcolor=blue,]{hyperref}
\usepackage{graphicx}
\usepackage{CJK}
\usepackage{verbatim}
\usepackage{physics}
\usepackage{ulem}
\usepackage{soul} 
\usepackage{amsmath}
\usepackage{bm}
\usepackage{xcolor}
\usepackage{amsfonts}

\begin{document}

\begin{CJK*}{UTF8}{bsmi}

\title{Quantum Printing and Erasure: Structured-Light Manipulation  of Skyrmions}
\author{Xiang Li (\CJKfamily{gbsn}李翔)}
\affiliation{Nordita, Stockholm University and KTH Royal Institute of Technology, Hannes Alfv\'ens v\"ag 12, SE-106 91 Stockholm, Sweden}

\author{Avinash Pathapati}
\affiliation{Nordita, Stockholm University and KTH Royal Institute of Technology, Hannes Alfv\'ens v\"ag 12, SE-106 91 Stockholm, Sweden}
\affiliation{Department of Physics and Institute for Materials Science,
University of Connecticut, Storrs, Connecticut 06269, USA}

\author{Yuefei Liu (\CJKfamily{gbsn}刘跃飞)}
\affiliation{Nordita, Stockholm University and KTH Royal Institute of Technology, Hannes Alfv\'ens v\"ag 12, SE-106 91 Stockholm, Sweden}
\affiliation{Center for Quantum Spintronics, Department of Physics,
Norwegian University of Science and Technology NTNU, NO-7491 Trondheim, Norway}

\author{Alexander V. Balatsky}
\affiliation{Nordita, Stockholm University and KTH Royal Institute of Technology, Hannes Alfv\'ens v\"ag 12, SE-106 91 Stockholm, Sweden}
\affiliation{Department of Physics and Institute for Materials Science,
University of Connecticut, Storrs, Connecticut 06269, USA}

\date{\today}

\begin{abstract}
Light--matter interaction imprints optical spin (SAM) and orbital angular momentum (OAM) onto the magnetic order, nucleating skyrmions even in the absence of chiral interactions. This process exemplifies quantum printing, a general framework in which coherent optical information is imprinted into matter. We show that this process is fully reversible. Reversing the optical SAM completely erases the imprinted textures and restores the initial ordered state, a mechanism we term quantum erasure. Furthermore, by combining quantum printing and erasure and exploiting OAM, we generate complex topological textures, including skyrmioniums, nested structures hosting OAM-dependent anti-skyrmions, and higher-charge skyrmions. Finally, using machine learning for pulse shaping, we minimize the pulse energy, thereby bringing the process closer to experimental realization. These results provide a deterministic and reversible route to synthesize complex topological textures on demand, establishing a programmable and material-agnostic platform for topological information encoding.
\end{abstract}

\maketitle
\end{CJK*}
\setcounter{secnumdepth}{2}
%===============================================================================
\section{Introduction}
\label{sec:intro}
%===============================================================================
Skyrmions have emerged as an active research field in magnetism and spintronics~\cite{2026skyrmionicsroadmap,Nagaosa2012}, driven by both fundamental interest and potential applications such as racetrack memory~\cite{Fert2013}, microwave devices~\cite{PhysRevLett.108.017601}, and unconventional computing~\cite{skyrmion_for_unconventional_computing}.
Conventionally, the formation and stabilization of skyrmions require special material systems, such as chiral materials exhibiting the Dzyaloshinskii--Moriya interaction (DMI)~\cite{DMI01,DMI02,DMI03,DMI04,DMI05,DMI06}. This reliance on special materials drives our search for alternative routes that employ only simple materials with no DMI.

In this context, a recently emerged concept known as \textit{quantum printing}~\cite{aeppli2025quantumprinting,QuantumPrintingI,QuantumPrintingII}, in which light--matter interaction is exploited to generate skyrmions, offers a promising route.
Optical manipulation of magnetic order through polarization-dependent optomagnetic effects has been extensively studied~\cite{RevModPhys.82.2731}.
Recent work by Liu et al.~\cite{liu2026quantumprintinglaguerregaussianbeam} has demonstrated that a circularly polarized structured light beam, namely a beam with spin angular momentum (SAM) $s$, can create a skyrmion with topological charge $Q=1$ in a non-chiral two-dimensional ferromagnetic system with only the exchange interaction.
The underlying process is essentially the imprinting of photon chirality onto the magnetic system.
This mechanism could thus lead to the programmable, ultrafast, and material-agnostic generation of topological textures.

In this paper, we show that quantum printing can be  fully reversible and can be further extended to higher-$Q$ textures with an erasable internal structure. 
Whereas previous work demonstrated only the writing of a skyrmion, reversing the spin angular momentum of the incident light erases the imprinted skyrmion and restores the uniform magnetic state, a process we refer to as \textit{quantum erasure}. 
We also extend skyrmion quantum printing to higher-$Q$ textures with a richer internal structure. 
We further show that quantum erasure of their internal structure provides a route to prepare simple higher-$Q$ skyrmions whose skyrmion density is concentrated at the boundary.

To bring these reversible operations closer to experimental realization, we  use machine learning to design pulse waveforms for these processes. 
Since the field strengths required to write or erase such textures are very high and lie beyond the reach of continuous-wave sources, we consider intense, few-cycle pulses~\cite{THzSourceReview,THzSource100MV/cm,THzSource260MV/cm}.  
The waveform of such a pulse is not unique, and the pulse energy required for writing or erasing is sensitive to its shape. 
Since direct search for an energy-minimal waveform is prohibitively expensive, we train a convolutional neural network as a surrogate classifier that predicts whether a given waveform writes a skyrmion~\cite{pulseshaping,pulseshaping01}. 
After training, we freeze the network and optimize the input waveform to minimize the total pulse energy subject to a successful prediction.

The paper is organized as follows.
Section~\ref{sec:write-erase} presents reversible skyrmion writing and erasure, together with the preparation of internally structured and higher-charge textures.
Section~\ref{sec:pulse_shaping} develops CNN-assisted pulse shaping and evaluates the reduction in writing energy relative to a Gaussian waveform as reference.
Section~\ref{sec:discussion} concludes and  discusses the broader implications and prospects for extending this optical control.

\begin{figure}[!t]
\centering
\includegraphics[width=0.45\textwidth]{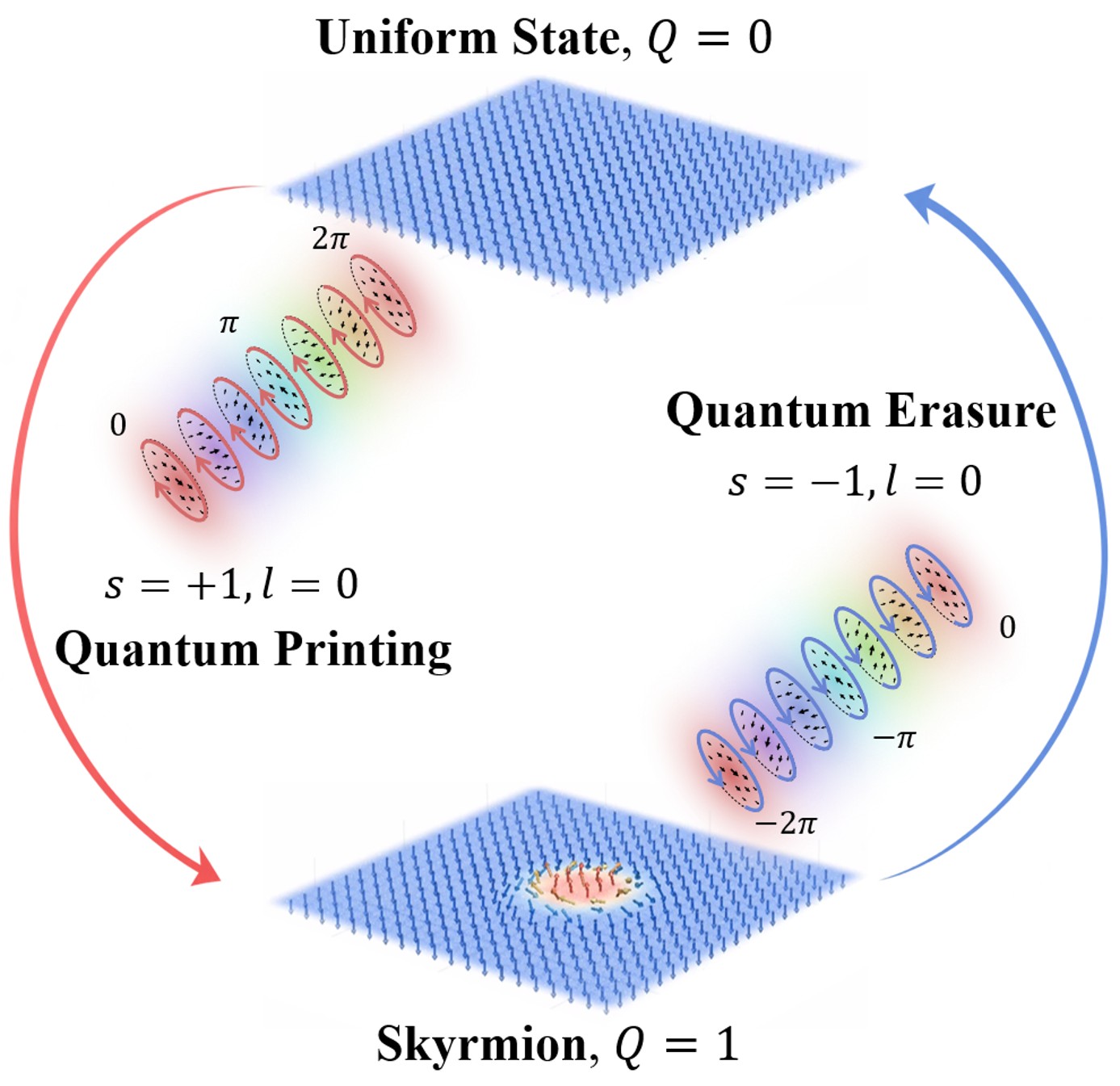}

\caption{
Schematic of reversible quantum printing and erasure.
The upper and lower magnetic configurations represent the uniform state ($Q=0$, $m_z=-1$) and the printed skyrmion ($Q=1$), respectively.
Following the counterclockwise cycle, a circularly polarized Gaussian pulse with spin angular momentum (SAM) $s=+1$ and orbital angular momentum (OAM) $\ell=0$ writes the skyrmion (red arrow, left).
An otherwise identical pulse with the opposite SAM, $s=-1$, erases the skyrmion and restores the uniform state (blue arrow, right), enabling repeated write--erase operations.
The magnetic configurations are snapshots from Landau--Lifshitz--Gilbert simulations, with parameters listed in Table~\ref{tab:app_magnetic_parameters}.
The local magnetization arrows are colored blue for $m_z<0$ and red for $m_z>0$; the sequences of ellipses illustrate the opposite circular polarizations of the two pulses.
}
\label{fig:invertible}
\end{figure}

%===============================================================================
\section{Printing and erasing skyrmions with structured light}
\label{sec:write-erase}
%===============================================================================
\subsection{Invertible quantum printing of skyrmions}
We first show that a circularly polarized Gaussian pulse carrying spin angular momentum (SAM) $s$ can imprint a skyrmion onto a uniformly magnetized two-dimensional ferromagnet. 
The magnetization evolves according to the Landau--Lifshitz--Gilbert (LLG) equation under the pulse's magnetic field, treated as an external field~\cite{LandauLifshitz1935theory,GilbertDamping}.
The magnetic dynamics and optical fields are specified in Appendices~\ref{app:magnetic_dynamics} and~\ref{app:optical_fields}, respectively.
The demonstration simulations span $600$~ps with a time step of $0.01$~ps.
At the driving frequency of $0.5$~THz, diffraction limits the spatial confinement of the optical field, resulting in magnetic textures with characteristic dimensions of several hundred micrometers.

This process is schematically shown in Fig.~\ref{fig:invertible}. 
We characterize the resulting magnetic texture by the skyrmion number
\begin{equation}
Q = \frac{1}{4\pi} \int \mathbf{m} \cdot \left( \frac{\partial \mathbf{m}}{\partial x} \times \frac{\partial \mathbf{m}}{\partial y} \right) dx\,dy,
\end{equation}
where $\mathbf{m}(\mathbf{r})$ is the normalized local magnetization~\cite{Nagaosa2012}.
The numerical evaluation of $Q$ is described in Appendix~\ref{app:topological_charge}.
A pulse with $s=+1$ and $\ell=0$ acting on an initial state $m_z=-1$ directly imprints a skyrmion with $Q=1$ at the center of the beam.
Reversing both the SAM and the initial magnetization ($s=-1$, $m_z=+1$) yields a skyrmion with $Q=-1$. 
Importantly, increasing the pulse intensity does not increase the magnitude of $Q$; it merely enlarges the spatial area of the skyrmion.
This behavior indicates that the resulting topological charge is coherently determined by the light's quantum numbers rather than being generated thermally by energy absorption.
We view this systematic response of the magnetic order as an example of \textit{quantum printing}~\cite{QuantumPrintingI,QuantumPrintingII,aeppli2025quantumprinting}, where the magnetic material senses and translates the incident quantum numbers into a well-defined topological state.

A key finding of this work is that the quantum printing process is fully invertible. Figure~\ref{fig:invertible} illustrates this invertible process. 
Starting from the printed skyrmion with $Q=1$ (on an $m_z=-1$ background), we apply a pulse with the opposite SAM, $s=-1$, while keeping all other parameters identical. 
As a result, the skyrmion is completely erased: the system returns to the uniform $m_z=-1$ state, and the topological charge reverts to $Q=0$. We term this reverse process \textit{quantum erasure}.
Crucially, the strict requirement of the opposite SAM confirms that both writing and erasing are driven by coherent information transfer, that is, the sign of the SAM, rather than by thermal effects.
This reversibility enables repeated write--erase--rewrite operations.
The full time evolution of the write--erase cycle, including the formation and subsequent removal of the skyrmion, is shown in Supplemental Movies~\cite{supplemental}.
The MATLAB code used to simulate the magnetization dynamics and generate the corresponding videos is publicly available on GitHub~\cite{Li2026QuantumPrintingCode}.

\begin{figure*}[!t]
\centering
%--------------------------------------------------------
\begin{minipage}[b]{0.9\linewidth}
\centering
\includegraphics[width=0.95\linewidth]{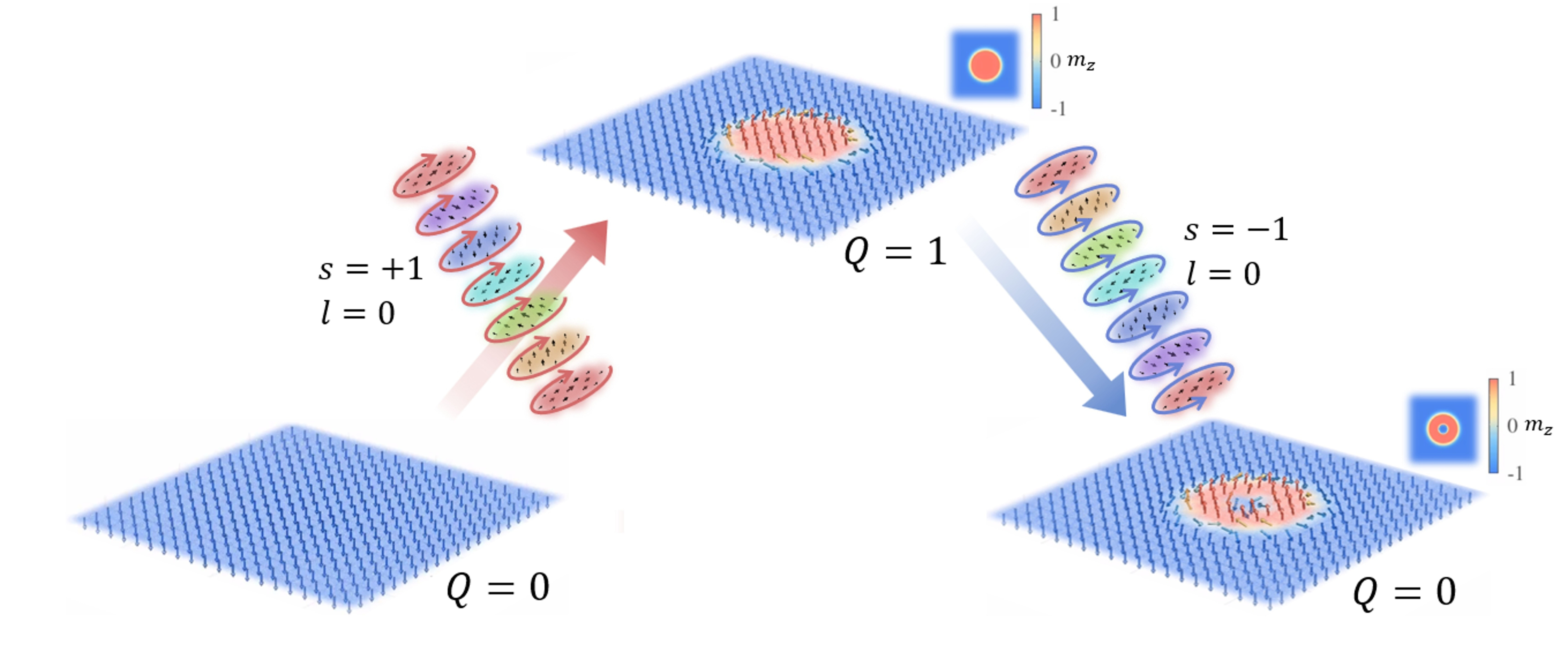}\\[2pt]
{\small (a) Spatially selective erasure}
\end{minipage}

\vspace{1.5em} 

%-------------------------------------------------------
\begin{minipage}[b]{0.9\linewidth}
\centering
\includegraphics[width=0.95\linewidth]{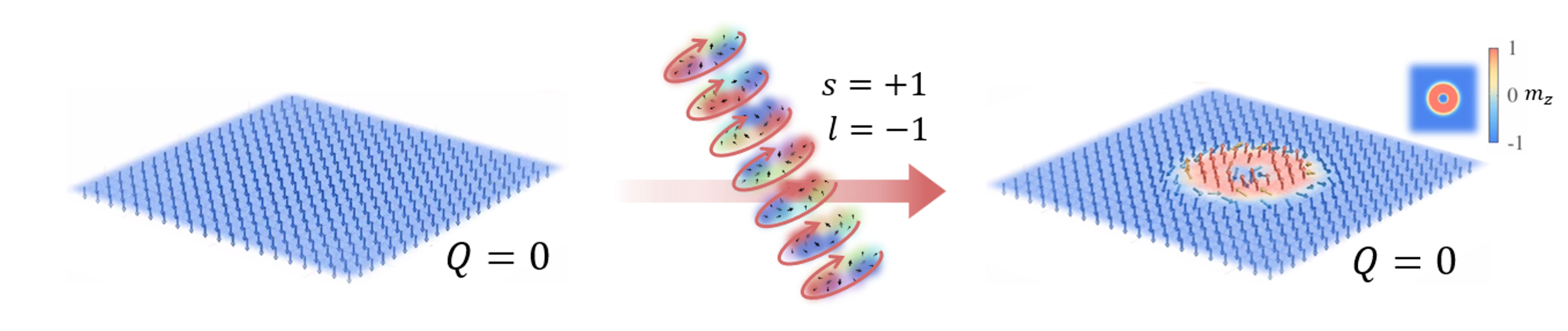}\\[2pt]
{\small (b) Quantum printing with OAM}
\end{minipage}

\caption{
Engineering structured topological textures. 
(a)~Spatially selective erasure: a tightly focused erasing beam acts only on the 
center of a large skyrmion. The central core ($m_z=+1$) is flipped back to 
$m_z=-1$, converting the original skyrmion into a nested texture. The inner core 
carries \(Q=-1\) and the outer ring carries \(Q=1\), yielding a net topological 
charge of \(Q=0\) (a skyrmionium).
(b)~Quantum printing with OAM: an LG beam with \(s=+1\) and finite OAM quantum 
number (e.g., \(\ell=-1\)) directly imprints a skyrmionium texture in a 
single step due to its phase singularity.
}
\label{fig:structured}
\end{figure*}

\subsection{Quantum printing of structured topological textures}

Beyond the reversible write--erase cycle, the combined use of quantum printing and erasure can generate spin textures with complex internal structures.

A prime example of such structural engineering is the creation of a skyrmionium via spatially selective quantum erasure.
If the erasing pulse has an insufficient intensity or a beam waist smaller than the target texture, only a portion of the printed skyrmion is erased. 
A particularly intriguing scenario arises when a tightly focused erasing beam is applied to the center of a large printed skyrmion [Fig.~\ref{fig:structured}(a)]. 
The reverse pulse flips the central core (\(m_z=+1\)) back to \(m_z=-1\), converting the printed \(m_z=+1\) region into a ring. 
This creates a smaller nested texture with $Q=-1$ inside the larger skyrmion, also known as a skyrmionium~\cite{Skyrmionium,Skyrmionium01,SkyrmionBags,skyrmionBags01}. 
The net topological charge of the entire system thus becomes $Q = 1 + (-1) = 0$, where the outer boundary contributes $Q=1$ and the inner texture contributes $Q=-1$. 
This spatial selectivity highlights the capability of quantum erasure not only to reset the state but also to engineer complex nested topological textures.

To further enrich the structural complexity of the printed textures, one can exploit additional optical quantum numbers beyond the SAM. 
Structured light can also carry an orbital angular momentum (OAM) quantum number \(\ell\), realized 
by Laguerre--Gaussian (LG) beams~\cite{LGBeam,LGBeam01}. 
Introducing this degree of freedom opens up a vastly expanded design space for quantum printing.

Notably, the skyrmionium generated above through spatially selective erasure can alternatively be imprinted in a single step by an LG beam carrying \(s=+1\) and an OAM quantum number \(\ell\) (such as \(\ell=\pm 1, \pm 2, \dots\)). 
This direct generation is enabled by the phase singularity inherent in the LG beam, which results in a vanishing intensity at the center of the beam.
Consequently, the central region remains largely unaffected and retains its initial $m_z=-1$ state, whereas the surrounding high-intensity ring drives the local magnetization to $m_z=+1$, as illustrated in Fig.~\ref{fig:structured}(b). 
This naturally produces a ring-shaped domain that encloses an inner core of $Q=-1$ and an outer boundary of $Q=1$, yielding a net topological charge of $Q=0$ and directly forming a skyrmionium.

\begin{figure*}[!t]
\centering
\includegraphics[width=\linewidth]{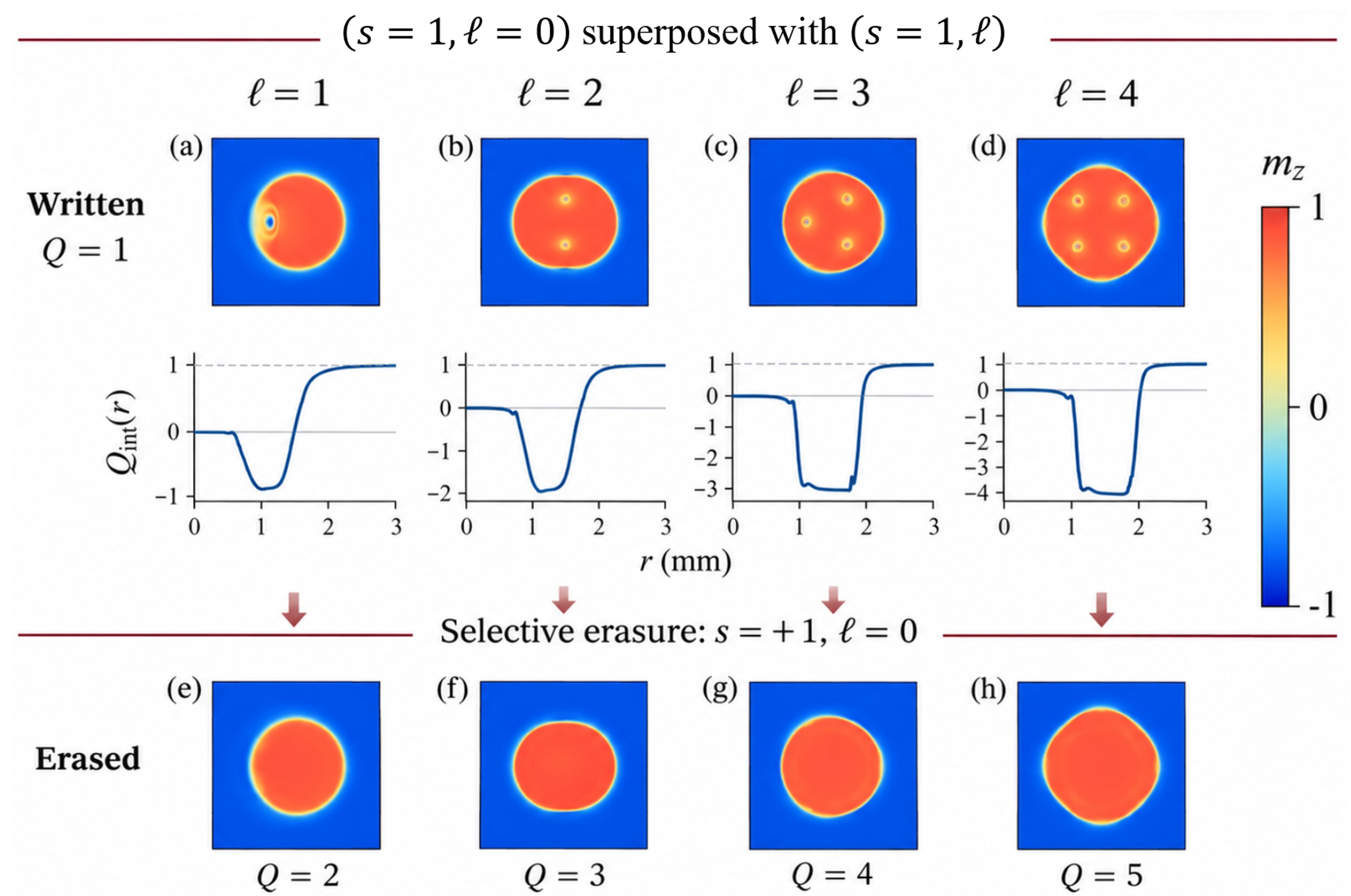} 

\caption{
Topological engineering by coherent optical superposition and selective erasure.
(a)--(d)~Magnetic textures written by superposing two pulses with $s=+1$: a Gaussian mode with $\ell=0$ and an LG mode with $\ell=1,2,3,4$, respectively.
Each texture has net charge $Q=1$ and contains $\ell$ internal structures carrying $Q=-1$ each.
The curves directly beneath these panels show the corresponding radially integrated topological charge $Q_{\mathrm{int}}(r)$.
Their negative contributions resolve the internal structures, while the outer boundary restores the total charge to $Q=1$.
(e)--(h)~Corresponding textures after selective erasure by a subsequent Gaussian pulse with $s=+1$ and $\ell=0$.
Removing the internal structures leaves textures with $Q=\ell+1=2,3,4,5$, respectively.
All magnetic maps cover $x,y\in[-3,3]\,\mathrm{mm}$ and share the color scale $m_z=M_z/M_s$ shown on the right.
}
\label{fig:superposition}
\end{figure*}

Rather than merely exploiting the phase singularity, the OAM degree of freedom acts as an independent quantum number that significantly expands the structural diversity of printed magnetic textures.
One way to achieve this is through the coherent superposition of an \(s=+1, \ell=0\) 
Gaussian pulse with an \(s=+1, \ell \neq 0\) LG mode, which generates complex light fields that imprint magnetic textures with richer internal structures~\cite{superposition_LGModes}.
At sufficient pulse intensities, while the superposed light still produces a texture with an overall topological charge of \(Q=1\), its interior is highly structured, hosting \(\ell\) distinct smaller skyrmions each carrying \(Q=-1\), as shown in Fig.~\ref{fig:superposition}(a)--(d).
We define the integrated topological charge \(Q_{\text{int}}(r)\) as the skyrmion number enclosed within a circular area of radius \(r\). 
\begin{equation}
Q_{\text{int}}(r) = \frac{1}{4\pi} \iint_{x^2+y^2 \le r^2} \mathbf{m} \cdot 
\left( \frac{\partial \mathbf{m}}{\partial x} \times \frac{\partial 
\mathbf{m}}{\partial y} \right) dx\,dy.
\end{equation}
The radial charge profiles beneath Fig.~\ref{fig:superposition}(a)--(d) resolve the contributions of the internal cores and the outer boundary.
The $\ell$ inner cores contribute $Q=-1$ each, while the outer boundary contributes $Q=\ell+1$, giving a net charge $Q=(\ell+1)-\ell=1$.
The spatial extent of the \(\ell\) inner \(Q=-1\) skyrmions shrinks as the pulse intensity increases. 
This rich nested configuration is fully consistent with the \(\ell\)-fold rotational symmetry of the superposed optical field.

We note that the formation of this rich structure is dependent on the pulse intensity. 
At moderate intensities, the outer boundary only acquires \(Q=1\) while the \(\ell\) inner cores are already formed, resulting in an intermediate state with a net topological charge of \(Q = 1 + \ell\times(-1) = 1-\ell\). 
Even at sufficiently high intensities, this \(1-\ell\) state typically appears transiently during the magnetization dynamics. 
This transient configuration is closely related to the skyrmion bags~\cite{SkyrmionBags,skyrmionBags01}.

The significance of these structures lies in their internal encoding. 
Although all these textures share the same overall topological charge of \(Q=1\), their internal skyrmion numbers are uniquely dictated by \(\ell\). 
Specifically, a simple \(s=+1, \ell=0\) pulse generates a standard skyrmion (the \(0\)-th state), whereas the superposed fields produce textures with \(\ell\) embedded inner cores (the \(\ell\)-th state). 
This provides a clear demonstration of \textit{quantum printing}: the optical quantum number \(\ell\) is faithfully retained in the magnetic order, providing a direct pathway to encode and read out integer information via the internal topological charge distribution.

By combining these nested topological textures with spatially selective erasure, 
we can further obtain simple higher-\(Q\) textures. When a subsequent \(s=+1, \ell=0\) Gaussian pulse is applied to the textures shown in Fig.~\ref{fig:superposition}(a)--(d), it acts as a local eraser to unwind the inner \(Q=-1\) structures relative to the $m_z=+1$ background. 
This process leaves only an intact outer boundary carrying \(Q=\ell+1\), as shown in Fig.~\ref{fig:superposition}(e)--(h).

These results establish that the quantum printing and erasing processes provide a direct route to encode and manipulate topological information within magnetic textures exploiting structured light.

The dynamical generation, reconfiguration, and erasure of these complex textures are shown in Supplemental Movies~\cite{supplemental,Li2026QuantumPrintingCode}.

%===============================================================================
\section{Machine-learning-assisted pulse shaping}
\label{sec:pulse_shaping}
%===============================================================================

The high field strengths required for the write--erase operations described above pose challenges for experimental realization, including the generation of sufficiently intense pulses and the control of energy deposition and heating in the material.
Such high fields, approaching $10^{9}\,\mathrm{V/m}$, are more readily achieved with short, intense pulses than with continuous-wave sources~\cite{THzSource100MV/cm,THzSource260MV/cm,THzSourceReview}.
The temporal envelope of these pulses provides an additional degree of freedom to reduce the required energy and bring quantum printing closer to experimental realization~\cite{pulseshaping,pulseshaping01}. 
We use machine learning to efficiently search for waveforms that drive the desired topological transition at reduced energy cost.

Our approach combines a convolutional neural network (CNN) with magnetization dynamics simulations. 
Keeping the optical quantum numbers and spatial
structure fixed, we train the CNN on simulated pulse responses to predict whether an envelope drives the $Q=0\rightarrow Q=1$ writing transition.
The network then rapidly screens candidate waveforms, guiding both additional data collection and the search for lower-energy pulses~\cite{Surrogate}.
Promising candidates are verified by direct LLG simulations, which determine the lowest successful energy found.
This combination concentrates the computational effort on promising waveforms while retaining a physical verification of the writing outcome.

\begin{figure*}[!t]
\centering

%---------------------- Panel (a) ----------------------
\begin{minipage}[t]{0.48\textwidth}
\centering
\includegraphics[width=\linewidth]{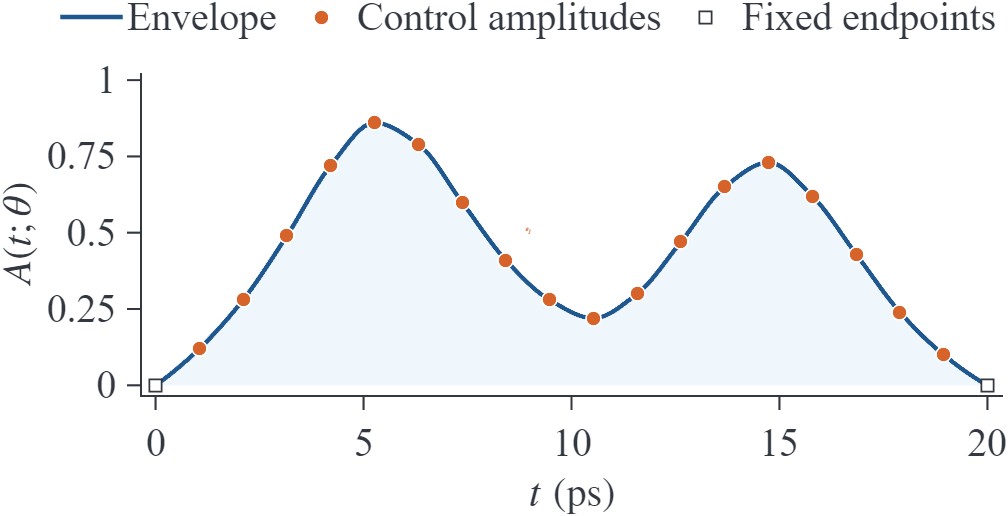}
\par\vspace{4pt}
{\small (a) Envelope parameterization}
\end{minipage}
\hfill
%---------------------- Panel (b) ----------------------
\begin{minipage}[t]{0.48\textwidth}
\centering
\includegraphics[width=\linewidth]{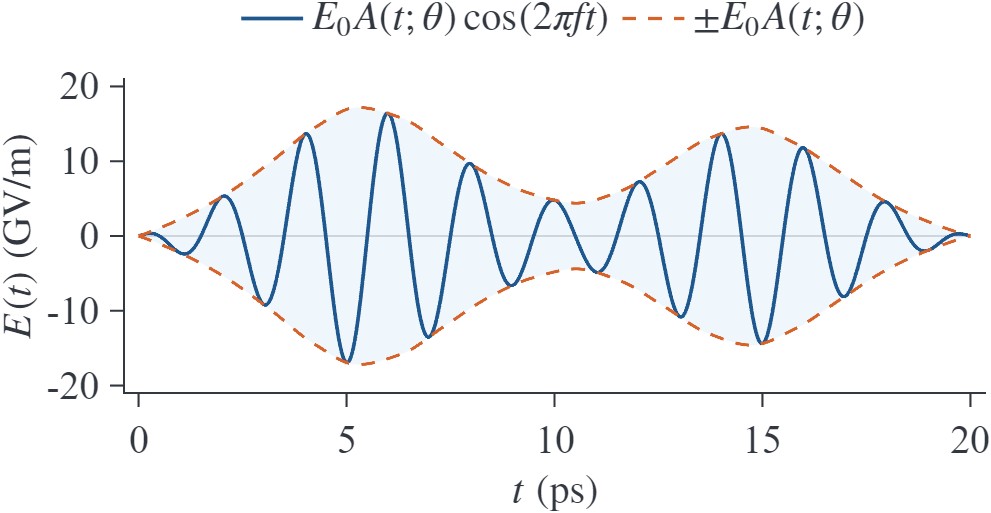}
\par\vspace{4pt}
{\small (b) Electric-field waveform}
\end{minipage}

\caption{
Pulse parameterization and electric-field waveform.
(a)~The envelope $A(t;\boldsymbol{\theta})$ is obtained by smooth
interpolation through adjustable control points, with fixed
zero-amplitude endpoints.
(b)~The oscillatory part of one Cartesian electric-field component, $E(t)=E_0A(t;\boldsymbol{\theta})\cos(2\pi f t)$, with the fixed spatial and polarization factors omitted.
The dashed curves indicate the upper and lower envelopes
$\pm E_0A(t;\boldsymbol{\theta})$.
Both panels show the same representative pulse.
}
\label{fig:pulse_parameterization}
\end{figure*}

We parameterize the pulse envelope by a finite set of control amplitudes that serve as the optimization variables.
Figure~\ref{fig:pulse_parameterization} illustrates how the envelope control points determine the electric waveform.
The parameters $\boldsymbol{\theta}$ specify the envelope amplitudes at uniformly spaced control times within a pulse window $0\leq t\leq T$, where $T$ is the fixed pulse duration.
Smooth interpolation between these points defines $A(t;\boldsymbol{\theta})$, with $A(0;\boldsymbol{\theta}) =A(T;\boldsymbol{\theta})=0$.
The resulting electric field is
\begin{equation}
\mathbf{E}(\mathbf{r},t;\boldsymbol{\theta}) = E_0 A(t;\boldsymbol{\theta})
\operatorname{Re}\!\left[
\mathbf{u}_{\mathrm{LG}}(\mathbf{r})e^{-i2\pi f t}
\right],
\label{eq:shaped_pulse}
\end{equation}
where $\mathbf{u}_{\mathrm{LG}}(\mathbf{r})$ denotes the dimensionless complex spatial mode of the prescribed LG field, defined in Appendix~\ref{app:optical_fields}.
We fix $E_0=20\,\mathrm{GV/m}$ and restrict the control amplitudes
to $0\leq\theta_j\leq1$, giving $0\leq A(t;\boldsymbol{\theta})\leq1$.
These choices jointly set the allowed envelope scale rather than the actual peak field of each pulse.
The spatial mode $\mathbf{u}_{\mathrm{LG}}(\mathbf{r})$, the frequency $f$, and the pulse duration $T$ also remain fixed during optimization.
We use $f=0.5\,\mathrm{THz}$ and $T=20\,\mathrm{ps}$, corresponding to a ten-cycle pulse window.
This parameterization reduces the pulse-shape search to an optimization over $\boldsymbol{\theta}$.

We quantify the energy cost of each candidate pulse by integrating the squared electric field over the pulse duration.
For the fixed LG mode, the spatial contribution is a constant
factor and can be omitted.
Substituting the temporal envelope of the circularly polarized field gives
\begin{equation}
\begin{aligned}
U[\boldsymbol{\theta}]
= E_0^2 \int_0^T A^2(t;\boldsymbol{\theta})\,dt.
\end{aligned}
\label{eq:ml_energy}
\end{equation}
We therefore minimize $U$ subject to successful skyrmion writing, identified by the simulated post-pulse topological charge.

\begin{figure*}[!t]
\centering

\makebox[\textwidth][c]{%
%====================== panel (a) ======================
\begin{minipage}[c]{0.48\textwidth}
\centering
\includegraphics[width=\linewidth]{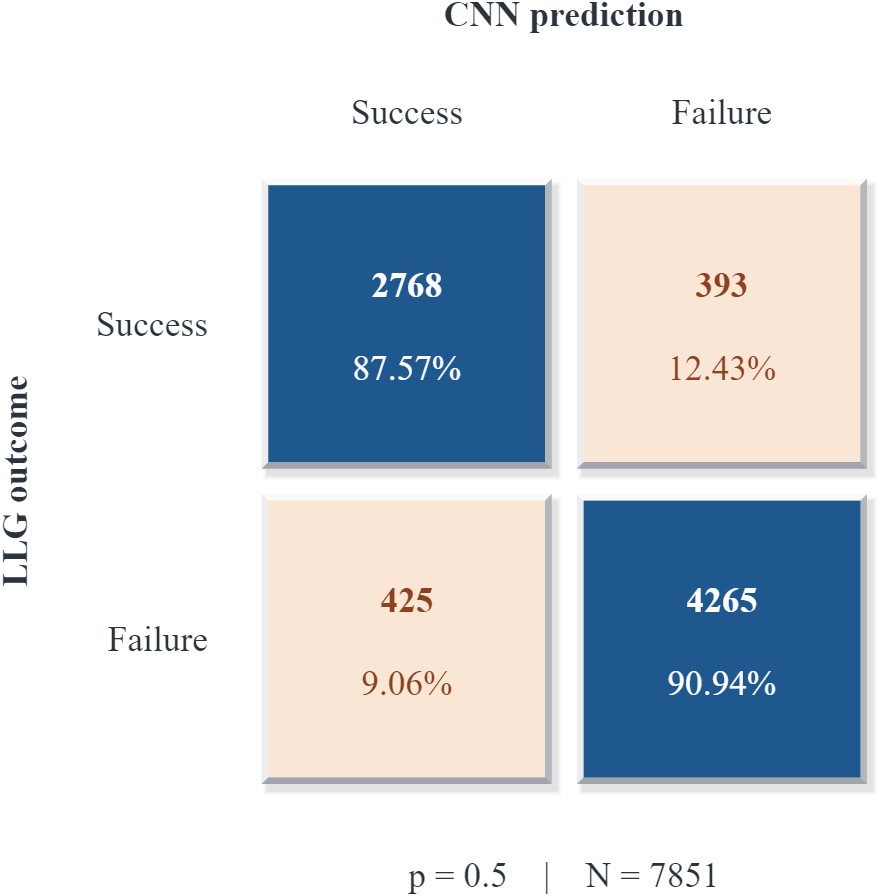}
\par\vspace{3pt}
{\small (a) Classification outcomes}
\end{minipage}%
\hspace{0.08\textwidth}%
%====================== panels (b), (c) ==============
\begin{minipage}[c]{0.40\textwidth}
\centering

\includegraphics[width=\linewidth]{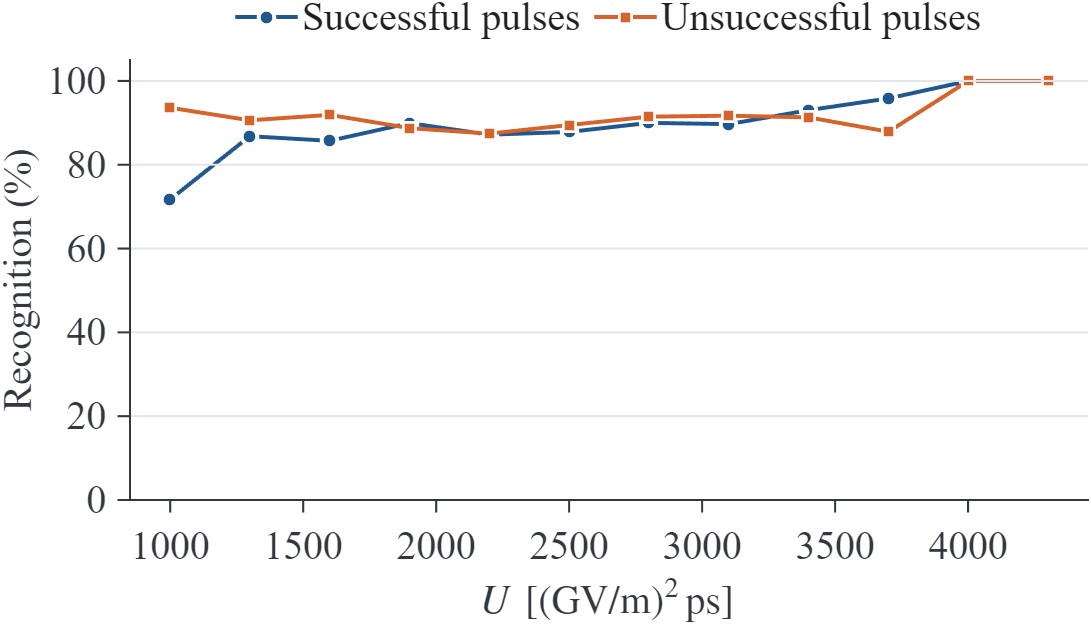}
\par\vspace{3pt}
{\small (b) Energy-dependent performance}

\par\vspace{1em}

\includegraphics[width=\linewidth]{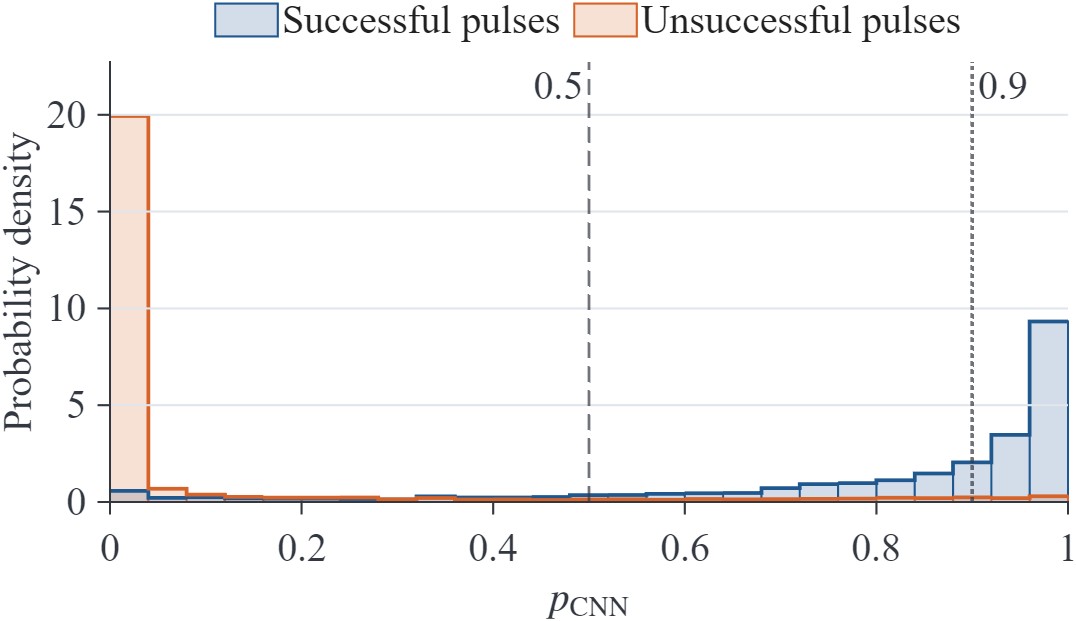}
\par\vspace{3pt}
{\small (c) CNN score distributions}

\end{minipage}%
}

\caption{
Predictive performance of the CNN on $7851$ held-out test waveforms.
(a)~Comparison between simulation-derived labels and CNN predictions
at a classification threshold of $p_{\mathrm{CNN}}=0.5$.
Cell counts are accompanied by percentages normalized within each
true class.
The model correctly identifies $2768$ successful pulses and
$4265$ unsuccessful pulses, with $393$ missed successes and
$425$ false positives.
The overall accuracy is $89.58\%$, the successful-pulse recognition
rate is $87.57\%$, and the unsuccessful-pulse recognition rate
is $90.94\%$.
Of the pulses predicted to succeed, $86.69\%$ are confirmed successes.
(b)~Recognition rates for successful and unsuccessful pulses
as functions of pulse energy $U$, evaluated in twelve equal-width
energy intervals.
Rates are omitted where the corresponding class has no test samples.
(c)~Distributions of the CNN score for genuinely successful and
unsuccessful pulses, normalized separately within each class.
Vertical lines indicate the classification threshold of $0.5$
and the candidate-selection threshold of $0.9$ used during optimization.
These results characterize the curated test distribution;
high-scoring optimization candidates still require direct
LLG verification.
}
\label{fig:cnn_performance}
\end{figure*}

We use a CNN surrogate to predict whether a pulse produces a $Q=1$ skyrmion after the driving field is removed.
Its inputs are the sampled envelope $A(t;\boldsymbol{\theta})$ and the corresponding pulse energy $U$.
The network combines waveform and energy information to return a score $p_{\mathrm{CNN}}\in[0,1]$, with values approaching unity indicating predicted successful writing and values approaching zero indicating predicted failure.
Training minimizes the weighted binary cross-entropy loss
\begin{equation}
\mathcal{L}
=
-\frac{1}{\sum_i w_i}
\sum_i w_i
\left[
y_i\ln p_i+(1-y_i)\ln(1-p_i)
\right],
\label{eq:cnn_loss}
\end{equation}
where $y_i$ is the simulation-derived success label and $p_i$ is the corresponding prediction.
The weights $w_i$ give greater importance to the less represented class within each energy interval.
Minimizing this loss drives the predicted scores toward unity for successful pulses and toward zero for unsuccessful pulses.
Network parameters are updated using the training data, while validation results select the final model.
The CNN architecture and training procedure are summarized in Appendix~\ref{app:cnn_architecture_training}, while
Appendix~\ref{app:cnn_fundamentals} provides a detailed explanation of the underlying network operations and training methods.
The resulting score provides a rapid prediction of the writing outcome, which remains subject to direct LLG verification.
The CNN's classification performance on held-out test data, including its dependence on pulse energy, is summarized in Fig.~\ref{fig:cnn_performance}.

The dataset combines random sampling with CNN-guided sampling to improve the representation of successful pulses at low energies.
For each randomly sampled $\boldsymbol{\theta}$, we solve the LLG equation from the uniformly magnetized initial state and label the pulse according to whether a $Q=1$ skyrmion remains after the field is removed.
Successful pulses become increasingly rare at low energies, yet sufficient successful examples are needed to resolve the boundary between writing and failure.
We therefore use an initial dataset to train a preliminary CNN, which identifies additional candidate envelopes likely to succeed near the lowest verified writing energies.
These candidates are evaluated by LLG simulations, and their outcomes, including both successes and failures, are added to the dataset.
Repeating this process concentrates data collection on scarce low-energy responses and provides improved training coverage in the region most relevant for energy minimization.

We then use the trained CNN to guide a search for lower-energy writing pulses, keeping the network parameters fixed throughout optimization.
Starting from multiple low-energy waveforms already confirmed to write skyrmions, we generate nearby candidates through small changes to $\boldsymbol{\theta}$.
We retain only candidates with lower energy than their starting pulse.
Those assigned a score $p_{\mathrm{CNN}}>0.9$ are evaluated by direct LLG simulations.
Simulation-confirmed successes can update the lowest-energy record and provide starting points for further optimization, whereas unsuccessful candidates are retained as additional training data.
This iterative search uses the CNN to identify promising waveform modifications and LLG simulations to confirm that the lower-energy pulses still produce skyrmions.

\begin{figure}[t]
\centering

%---------------------- Panel (a) ----------------------
\begin{minipage}[t]{0.48\textwidth}
\centering
\includegraphics[
    width=\linewidth,
    height=0.24\textheight,
    keepaspectratio
]{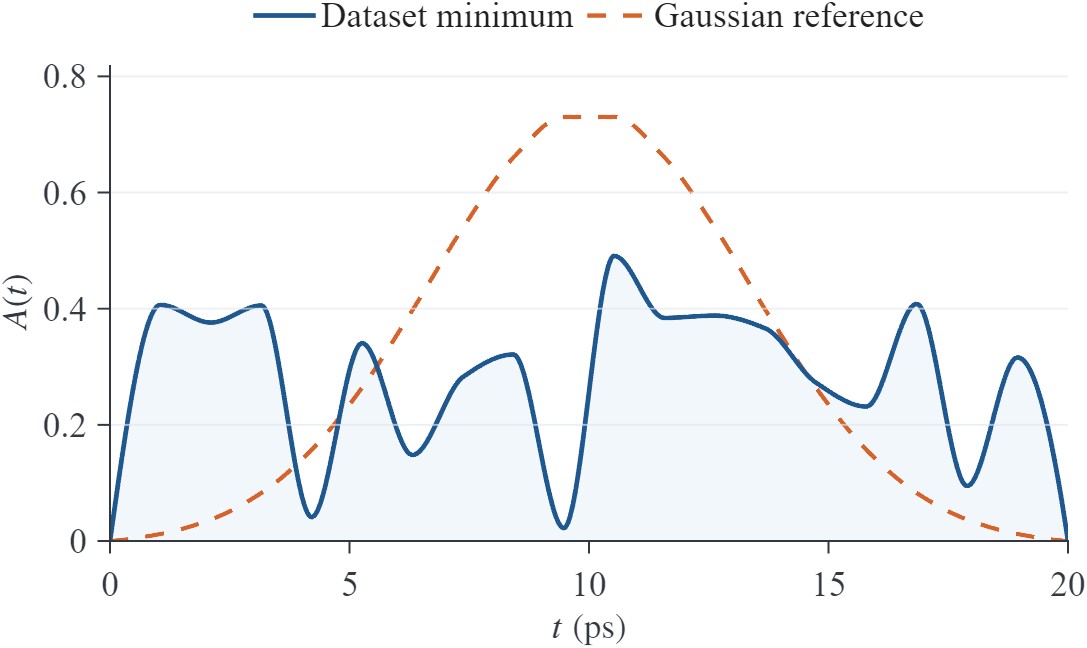}
\par\vspace{3pt}
{\small (a) Pulse envelopes}
\end{minipage}
\hfill
\par\vspace{3em}

%---------------------- Panel (b) ----------------------
\begin{minipage}[t]{0.48\textwidth}
\centering
\includegraphics[
    width=\linewidth,
    height=0.24\textheight,
    keepaspectratio
]{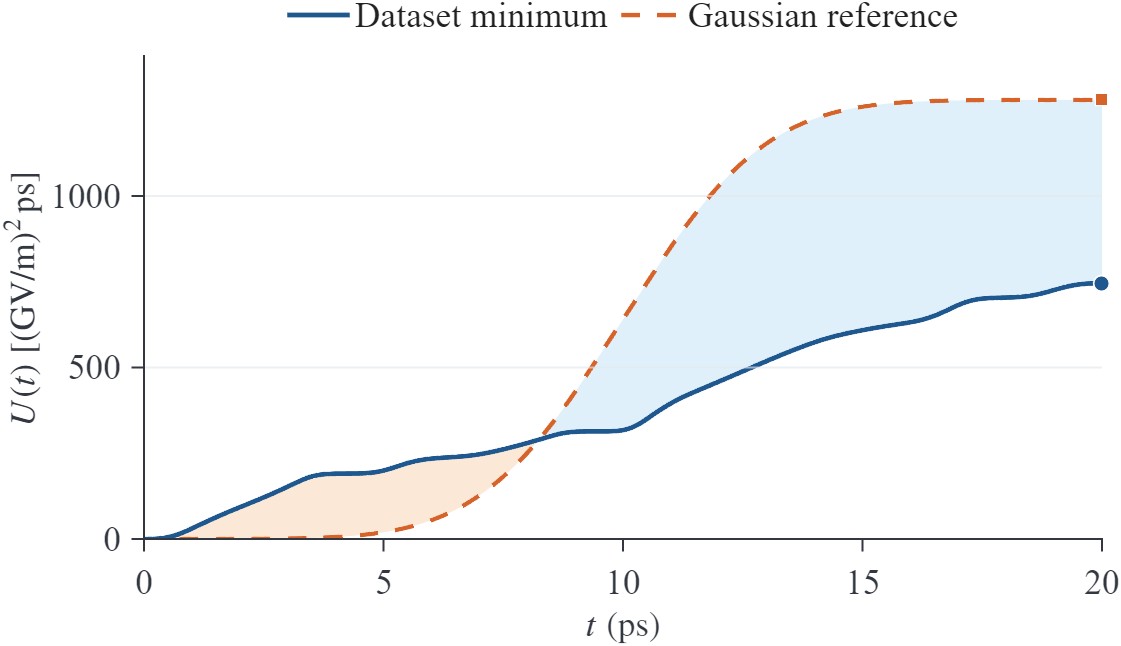}
\par\vspace{3pt}
{\small (b) Accumulated energy}
\end{minipage}

\caption{
Writing-energy comparison with a Gaussian reference.
(a)~The lowest-energy verified successful envelope in the current
dataset (blue), compared with the Gaussian reference at its lowest
verified successful amplitude (orange).
The Gaussian reference uses the same control-point representation,
with fixed width and center at $T/2$; only its amplitude is varied.
Both pulses share the same spatial mode, polarization, carrier
frequency, field scale, and pulse window, and both produce a
post-pulse $Q=1$ skyrmion in direct LLG simulations.
Envelope amplitudes are shown without separate peak normalization.
(b)~The corresponding accumulated energies,
$U(t)=E_0^2\int_0^t A^2(t')\,dt'$.
Blue and orange shading indicate intervals where the dataset
waveform has lower and higher accumulated energy than the Gaussian
reference, respectively.
The final values at $T=20\,\mathrm{ps}$ define the dataset minimum
$\widehat{U}_{\mathrm{th}}$ and Gaussian reference energy $U_{\mathrm{G}}$,
whose relative difference gives the energy reduction $\Delta_U$.
}
\label{fig:optimized_pulse}
\end{figure}

The search identifies a lowest verified writing energy of $\widehat{U}_{\mathrm{th}}=\text{745.5}\, (\mathrm{GV/m})^2\,\mathrm{ps}$, achieved by the envelope shown in Fig.~\ref{fig:optimized_pulse}(a).
The resulting $\widehat{U}_{\mathrm{th}}$ is an upper bound on the unknown global minimum within the chosen waveform family, rather than a proof of a unique optimal pulse.
To quantify the benefit of pulse shaping, we compare this waveform with the lowest-energy successful Gaussian pulse found under the same optical parameters and simulation conditions.
The Gaussian reference requires $U_{\mathrm{G}}=\text{1280.0}\,(\mathrm{GV/m})^2\,\mathrm{ps}$, giving an energy reduction of
\begin{equation}
\Delta_U
=
\frac{U_{\mathrm{G}}-\widehat{U}_{\mathrm{th}}}{U_{\mathrm{G}}}
\times100\%
=
\text{41.76}\%.
\label{eq:energy_reduction}
\end{equation}
The accumulated-energy curves in Fig.~\ref{fig:optimized_pulse}(b) show how this difference develops during the pulse.

The pulse-shaping code, simulation dataset, trained CNN, and Gaussian reference results are publicly available on GitHub~\cite{Li2026QuantumPrintingCode}.

These results establish temporal pulse shaping as a means of improving the energy efficiency of quantum printing.
The CNN supports this process through rapid waveform evaluation, targeted data collection near the writing threshold, and guidance of low-energy waveform optimization.
Control of optical angular momentum and pulse shape therefore
addresses two  aspects of quantum printing: i) the magnetic structure produced and ii) the energy required to produce it.
Together, these capabilities connect coherent control of magnetic topology with energy-efficient optical driving, bringing quantum printing closer to experimental realization.
With appropriate initial states, training data, and success
criteria, the same framework can be extended to quantum erasure and higher-charge textures, enabling comparisons of the energy costs of different structured-light operations.

%===============================================================================
\section{Conclusion and outlook}
\label{sec:discussion}
%===============================================================================
We establish a reversible form of quantum printing in which optical excitation can both be imprinted and erased, thus enabling the  control of  magnetic structure.
The ability to reset a configuration or modify selected regions brings in  quantum erasure as an ``inverse'' of quantum printing that enables on-demand creation and modification of magnetic properties.

We also took a next step in developing the concept of printing by optimizing pulses. Temporal pulse shaping adds an energy control dimension to optical control.
The comparison with the Gaussian reference shows that the same writing outcome can be achieved at lower energy by redistributing the driving field in time.
We show that CNN-assisted exploration makes this temporal freedom accessible for systematic design.
Together, spatial mode selection and temporal shaping provide complementary means of controlling the magnetic structure produced and the energy required to create it. 

For the outlook of proposed approach, we view  reversible quantum printing as a new approach that opens several directions for extending optical control of magnetic textures.
Combining writing and erasing with controlled skyrmion motion, driven by gradient fields or spin-polarized currents, could provide control over both the configuration and position of the printed structures~\cite{skyrmion_motion_gradient_field,skyrmion_motion}.
The approach may also be extended to other topological textures~\cite{beyondSkyrmions}, including merons~\cite{meron,Meron_experiments} and, in three-dimensional magnetic systems, hopfions~\cite{hopfion,hopfion_review,hopfion_Experiment}.
At the device level, integrating creation, transport, and erasure of functional structures offers a possible route toward rewritable skyrmion memories~\cite{skyrmion_electronics}, in which optical pulses prepare and reset magnetic states.

\begin{acknowledgments}
We thank Evan Wilson, Tien-Tien Yeh, and Daemo Kang for helpful discussions. This work was supported by DOE Quantum Rectification SC-0025580. 
X.~Li was supported by Nordita. 
\end{acknowledgments}
\bibliography{refs}

%====================== Appendices ===========================
\appendix
\clearpage
\onecolumngrid

\section{Magnetic dynamics and numerical methods}
\label{app:magnetic_dynamics}
%===============================================================================

 We consider a two-dimensional ferromagnet with exchange interactions and Zeeman coupling to the magnetic field of the incident light.
In the absence of intrinsic chiral interactions, this model isolates the role of optical driving in the creation and manipulation of magnetic textures.
The magnetization, assumed uniform across the layer thickness, is described by the unit vector field $\mathbf{m}(x,y;t)=\mathbf{M}(x,y;t)/M_s$, where $\mathbf{M}$ is the local magnetization and $M_s=|\mathbf{M}|$ is the
saturation magnetization, defined as the magnetic moment per unit volume in the fully aligned state.

The magnetization dynamics are governed by the Landau--Lifshitz--Gilbert (LLG) equation,
\begin{equation}
\frac{\partial\mathbf{m}}{\partial t}
=
-\gamma\mathbf{m}\times\mathbf{B}_{\mathrm{eff}}
+
\alpha\mathbf{m}\times
\frac{\partial\mathbf{m}}{\partial t},
\label{eq:app_llg_implicit}
\end{equation}
where $\gamma=g\mu_B/\hbar$ is the gyromagnetic ratio, $g$ is the Land\'e $g$ factor, $\mu_B$ is the Bohr magneton, and $\alpha$ is the Gilbert damping constant~\cite{LandauLifshitz1935theory,GilbertDamping}.
Equation~\eqref{eq:app_llg_implicit} is
rearranged into the explicit form used in the simulations,
\begin{equation}
\frac{\partial\mathbf{m}}{\partial t}
=
-\frac{\gamma}{1+\alpha^2}
\big[
\mathbf{m}\times\mathbf{B}_{\mathrm{eff}}
+
\alpha\mathbf{m}\times
(\mathbf{m}\times\mathbf{B}_{\mathrm{eff}})
\big].
\label{eq:app_llg_explicit}
\end{equation}
The effective field $\mathbf{B}_{\mathrm{eff}}$ is determined by the exchange and Zeeman contributions to the magnetic energy, which, for a layer of thickness $h$, is
\begin{equation}
\mathcal{E}[\mathbf{m},t]
= h\int_{\Omega} d^2r\,
\bigg\{
A_{\mathrm{ex}}
\left[
|\partial_x\mathbf{m}|^2
+
|\partial_y\mathbf{m}|^2
\right]
-
M_s\mathbf{B}_{\mathrm{opt}}(\mathbf{r},t)
\cdot\mathbf{m}(\mathbf{r},t)
\bigg\},
\label{eq:app_magnetic_energy}
\end{equation}
where $\Omega$ is the simulated area, $A_{\mathrm{ex}}$ is the exchange stiffness, and $\mathbf{B}_{\mathrm{opt}}$ is the optical magnetic field defined in Appendix~\ref{app:optical_fields}.
The model includes no Dzyaloshinskii--Moriya interaction, magnetic anisotropy, dipolar field, static bias field, or stochastic thermal field.
Functional differentiation gives
\begin{equation}
\mathbf{B}_{\mathrm{eff}}
=
-\frac{1}{M_s h}
\frac{\delta\mathcal{E}}{\delta\mathbf{m}}
=
\frac{2A_{\mathrm{ex}}}{M_s}
\nabla^{2}\mathbf{m}
+
\mathbf{B}_{\mathrm{opt}},
\label{eq:app_effective_field}
\end{equation}
where $\nabla^{2}=\partial_x^2+\partial_y^2$, and the uniform thickness cancels from the effective field.
The parameter values are chosen to represent physically reasonable exchange and magnetization scales~\cite{Li2014Fe}.
We use $\alpha=0.25$ to describe appreciable magnetic damping while retaining precessional dynamics~\cite{Schellekens2013}.

The writing simulations start from the uniformly magnetized state $\mathbf{m}=-\hat{\mathbf{z}}$.
For erasure and subsequent editing operations, the initial condition is the magnetic configuration produced by the preceding excitation.
After each pulse, the magnetization continues to evolve with $\mathbf{B}_{\mathrm{opt}}=0$, allowing the resulting texture to be evaluated after removal of the driving field.

The equations are evaluated on a uniform Cartesian mesh.
For equal mesh spacings $\Delta x=\Delta y=\Delta$, the exchange Laplacian at an
interior grid point is approximated by
\begin{equation}
(\nabla^{2}\mathbf{m})_{i,j}
\simeq \frac{1}{\Delta^2}
\big(
\mathbf{m}_{i+1,j}+\mathbf{m}_{i-1,j}
+\mathbf{m}_{i,j+1}+\mathbf{m}_{i,j-1}
-4\mathbf{m}_{i,j}
\big).
\label{eq:app_discrete_laplacian}
\end{equation}
We consider a square computational domain $\Omega=[-L/2,L/2]\times[-L/2,L/2]$ of side length $L$ and impose homogeneous Neumann boundary conditions,
\begin{equation}
\left.(\hat{\mathbf{n}}\cdot\nabla)\mathbf{m}
\right|_{\partial\Omega}=0,
\label{eq:app_boundary_condition}
\end{equation}
where $\partial\Omega$ denotes the domain boundary and $\hat{\mathbf{n}}$ is its outward unit normal.

Time integration uses an explicit Euler step followed by normalization of each local magnetization vector.
Writing the right-hand side of Eq.~\eqref{eq:app_llg_explicit} as $\mathbf{F}(\mathbf{m},t)$, the update is
\begin{equation}
\widetilde{\mathbf{m}}_{i,j}^{\,n+1}
=
\mathbf{m}_{i,j}^{\,n}
+
\Delta t\,
\mathbf{F}_{i,j}(\mathbf{m}^{\,n},t_n),
\label{eq:app_euler_step}
\end{equation}
followed by
\begin{equation}
\mathbf{m}_{i,j}^{\,n+1}
=
\frac{
\widetilde{\mathbf{m}}_{i,j}^{\,n+1}
}{
\left|
\widetilde{\mathbf{m}}_{i,j}^{\,n+1}
\right|
}.
\label{eq:app_spin_normalization}
\end{equation}
The normalization maintains $|\mathbf{m}_{i,j}|=1$ throughout the calculation.

The parameter values used in the demonstration simulations and machine-learning dataset generation are listed separately in Table~\ref{tab:app_magnetic_parameters}, with common magnetic parameters but different spatial and temporal discretizations.
The coarser spatial mesh used for dataset generation reduces the computational cost of large-scale sampling.
The implementation uses millimeters for spatial coordinates, picoseconds for time, and tesla for magnetic fields.

\begin{table*}[tb]
\caption{
Magnetic parameters and numerical settings for demonstration
simulations and machine-learning dataset generation.
}
\label{tab:app_magnetic_parameters}
\begin{ruledtabular}
\begin{tabular}{lccc}
Parameter & Symbol & Demonstration simulations & Dataset generation \\
\hline
Exchange stiffness
& $A_{\mathrm{ex}}$
& \multicolumn{2}{c}{$2.1\times10^{-11}\,\mathrm{J/m}$} \\

Saturation magnetization
& $M_s$
& \multicolumn{2}{c}{$1.7\times10^{6}\,\mathrm{A/m}$} \\

Gilbert damping
& $\alpha$
& \multicolumn{2}{c}{$0.25$} \\

Gyromagnetic ratio
& $\gamma$
& \multicolumn{2}{c}{$0.176\,\mathrm{ps^{-1}T^{-1}}$} \\

\hline
Domain side length
& $L$
& $6\,\mathrm{mm}$
& $5\,\mathrm{mm}$ \\

Grid points
& $N_x\times N_y$
& $200\times200$
& $120\times120$ \\

Grid spacing
& $\Delta x=\Delta y$
& $30.15\,\mu\mathrm{m}$
& $42.02\,\mu\mathrm{m}$ \\

Time step
& $\Delta t$
& $0.01\,\mathrm{ps}$
& $0.002\,\mathrm{ps}$ \\

Simulation duration
& $t_{\mathrm{sim}}$
& $600\,\mathrm{ps}$
& $22\,\mathrm{ps}$ \\

\end{tabular}
\end{ruledtabular}
\end{table*}

%-------------------------------------------------------------------------------
\section{Evaluation of topological charge}
\label{app:topological_charge}
%-------------------------------------------------------------------------------

We characterize the topology of the magnetic textures using the skyrmion number $Q(t)$ and the associated topological charge density $q(\mathbf{r},t)$.
For the normalized magnetization field $\mathbf{m}(\mathbf{r},t)$, these quantities are defined as~\cite{Nagaosa2012}
\begin{equation}
\begin{aligned}
q(\mathbf{r},t)
&=
\frac{1}{4\pi}
\mathbf{m}\cdot
\left(
\partial_x\mathbf{m}
\times
\partial_y\mathbf{m}
\right),\\
Q(t)
&=
\int_{\Omega}q(\mathbf{r},t)\,d^2r.
\end{aligned}
\label{eq:app_continuum_charge}
\end{equation}
While $Q$ gives the net topological charge, the spatial distribution of $q$ distinguishes internal structures whose oppositely signed contributions may cancel in the total.

The topological charge is evaluated geometrically by summing the oriented areas traced by the magnetization on the unit sphere~\cite{Define_skyrmion_number}.
Since $|\mathbf{m}|=1$, each local magnetization direction corresponds to a point on this sphere.
The continuum quantity $\mathbf{m}\cdot(\partial_x\mathbf{m}\times\partial_y\mathbf{m})\,d^2r$ is the oriented spherical area associated with an infinitesimal element of the magnetic layer.
Its spatial integral therefore measures the total signed area covered by the magnetization field on the unit sphere.

To implement this construction on the mesh, each square cell is divided along the diagonal connecting $(i,j)$ and $(i+1,j+1)$.
Both resulting triangles are traversed counterclockwise in the $xy$ plane.
For a triangle with vertices $a$, $b$, and $c$, the corresponding unit vectors $\mathbf{m}_a$, $\mathbf{m}_b$, and $\mathbf{m}_c$ define a spherical triangle whose edges are the shortest great-circle arcs between these directions.
Its oriented area is the solid angle $\Omega_{abc}$.

We introduce
\begin{equation}
N_{abc}
=
\mathbf{m}_a\cdot
(\mathbf{m}_b\times\mathbf{m}_c)
\end{equation}
and
\begin{equation}
D_{abc}
=
1+\mathbf{m}_a\cdot\mathbf{m}_b
+\mathbf{m}_b\cdot\mathbf{m}_c
+\mathbf{m}_c\cdot\mathbf{m}_a.
\label{eq:app_solid_angle_denominator}
\end{equation}
For a nondegenerate spherical triangle, the solid angle satisfies
\begin{equation}
e^{i\Omega_{abc}/2}
=
\frac{D_{abc}+iN_{abc}}
{\sqrt{D_{abc}^{\,2}+N_{abc}^{\,2}}}.
\label{eq:app_solid_angle_phase}
\end{equation}
Thus, $\Omega_{abc}/2$ is the phase of the complex number
$D_{abc}+iN_{abc}$, giving
\begin{equation}
\Omega_{abc}
=
2\,\operatorname{atan2}(N_{abc},D_{abc}).
\label{eq:app_solid_angle}
\end{equation}
Here, $\operatorname{atan2}(y,x)$ returns the phase of $x+iy$ in $(-\pi,\pi]$, using the signs of both arguments to select the correct quadrant.
This preserves the orientation and angular branch that would be lost by using $\arctan(y/x)$ alone.

The numerical topological charge is then
\begin{equation}
Q_{\mathrm{num}}
=
\frac{1}{4\pi}
\sum_{\triangle}\Omega_{\triangle},
\label{eq:app_discrete_charge}
\end{equation}
where the sum includes both triangles of every mesh cell. 
Spatially resolved contributions are obtained by restricting the solid-angle sum to the region of interest.

\section{Structured optical fields}
\label{app:optical_fields}

The incident electric field is constructed from a temporal envelope and a dimensionless vector mode that specifies its spatial structure and polarization.
For each beam, the complex field is written as
\begin{equation}
\widetilde{\mathbf{E}}(\mathbf{r},t)
=
E_0 A(t)\,
\mathbf{u}_{\mathrm{LG}}(\mathbf{r})
e^{-i(\omega t+\phi_0)},
\label{eq:app_complex_electric_field}
\end{equation}
where $E_0$ is the field scale, $A(t)$ is the temporal envelope, $\omega=2\pi f$ is the angular frequency, and $\phi_0$ is a constant phase offset.
The physical field is $\mathbf{E}=\operatorname{Re}\widetilde{\mathbf{E}}$.
The vector mode separates the spatial and polarization dependence as
\begin{equation}
\mathbf{u}_{\mathrm{LG}}(\mathbf{r})
=
u_{p\ell}(\mathbf{r})\boldsymbol{\epsilon}_s,
\label{eq:app_vector_lg_mode}
\end{equation}
where $u_{p\ell}$ is a scalar Laguerre--Gaussian (LG) mode and $\boldsymbol{\epsilon}_s$ is a unit polarization vector.
All beams propagate along the positive $z$ direction, and the magnetic layer lies in the focal plane $z=0$.
The fields are evaluated with refractive index $n=1$.

The scalar LG mode describes the spatial amplitude and phase of the beam~\cite{LGBeam,LGBeam01}.
It is indexed by the radial number $p$, which counts the radial nodes, and the azimuthal number $\ell$, which determines the phase winding around the beam axis and corresponds to an orbital angular momentum (OAM) of $\ell\hbar$ per photon along the propagation direction.
Using cylindrical coordinates $\rho=\sqrt{x^2+y^2}$ and
$\varphi=\operatorname{arg}(x+iy)$, we write
\begin{equation}
\begin{aligned}
u_{p\ell}(\rho,\varphi,z)
={}
C_{p\ell}\frac{w_0}{w(z)}
\left(\frac{\sqrt{2}\rho}{w(z)}\right)^{|\ell|}
\cdot
L_p^{|\ell|}
\left(\frac{2\rho^2}{w^2(z)}\right)
\cdot
\exp\left[-\frac{\rho^2}{w^2(z)}\right]
\cdot
\exp\left\{
i\left[
kz+\ell\varphi+
\frac{k\rho^2}{2R(z)}-\psi_{p\ell}(z)
\right]
\right\},
\end{aligned}
\label{eq:app_lg_mode}
\end{equation}
where $L_p^{|\ell|}$ is an associated Laguerre polynomial and
\begin{equation}
C_{p\ell}
=
\sqrt{\frac{2p!}{\pi(p+|\ell|)!}}.
\label{eq:app_lg_coefficient}
\end{equation}
Here, $w_0$ is the beam waist and $z_R=kw_0^2/2$ is the Rayleigh range, with $k=\omega/c$.
The beam radius $w(z)$, wavefront curvature $R^{-1}(z)$, and Gouy phase $\psi_{p\ell}(z)$ are given by
\begin{equation}
\begin{aligned}
w(z)
&=
w_0\sqrt{1+\left(\frac{z}{z_R}\right)^2},
\\
R^{-1}(z)
&=
\frac{z}{z^2+z_R^2},
\\
\psi_{p\ell}(z)
&=
(2p+|\ell|+1)\arctan\left(\frac{z}{z_R}\right).
\end{aligned}
\label{eq:app_lg_beam_parameters}
\end{equation}
All simulations considered in this paper use $p=0$.
At the magnetic layer, Eq.~\eqref{eq:app_lg_mode} therefore reduces to
\begin{equation}
u_{0\ell}(\rho,\varphi,0)
=
\sqrt{\frac{2}{\pi|\ell|!}}
\left(\frac{\sqrt{2}\rho}{w_0}\right)^{|\ell|}
e^{-\rho^2/w_0^2}
e^{i\ell\varphi}.
\label{eq:app_lg_focal}
\end{equation}
For $\ell=0$, this gives a Gaussian spatial profile; for $\ell\neq0$, the field vanishes on the beam axis.
The dimensionless normalization satisfies
\begin{equation}
\int_{\mathbb{R}^2}
|u_{p\ell}(x,y,z)|^2\,d^2r
=
w_0^2.
\label{eq:app_lg_spatial_integral}
\end{equation}
Consequently, fixing the field scale while varying $w_0$ does not fix the spatially integrated intensity.

The polarization vector specifies the relative amplitude and phase of the transverse electric-field components.
The circular polarizations are represented by
\begin{equation}
\boldsymbol{\epsilon}_s
=
\frac{
\hat{\mathbf{x}}
+
e^{-is\pi/2}\hat{\mathbf{y}}
}{\sqrt{2}}
=
\frac{
\hat{\mathbf{x}}-is\hat{\mathbf{y}}
}{\sqrt{2}},
\qquad s=\pm1.
\label{eq:app_polarization}
\end{equation}
The two components have equal amplitudes and a relative phase of $-s\pi/2$.

The demonstration simulations use Gaussian field envelopes,
\begin{equation}
A(t)
=
\exp\left[
-\frac{(t-t_c)^2}{\tau^2}
\right],
\label{eq:app_gaussian_envelope}
\end{equation}
where $t_c$ is the envelope center and $\tau$ determines its temporal width.

For multiple beams, the total electric field is obtained by coherent superposition,
\begin{equation}
\mathbf{E}_{\mathrm{tot}}(\mathbf{r},t)
=
\operatorname{Re}
\left[
\sum_j\widetilde{\mathbf{E}}_j(\mathbf{r},t)
\right],
\label{eq:app_field_superposition}
\end{equation}
where each component field has the form of Eq.~\eqref{eq:app_complex_electric_field}, with its own spatial mode, polarization, envelope, and carrier phase.

The magnetization is driven by the magnetic component of the incident optical field.
The transverse magnetic field is evaluated within the leading-order paraxial approximation~\cite{paraxial}, neglecting higher-order corrections associated with the spatial variation of the LG mode.
This paraxial approximation applies when the beam waist is sufficiently large relative to the wavelength for the LG mode considered.
For propagation along the positive $z$ direction, we therefore use
\begin{equation}
\widetilde{B}_x
=
-\frac{\widetilde{E}_y}{c},
\qquad
\widetilde{B}_y
=
\frac{\widetilde{E}_x}{c}.
\label{eq:app_transverse_magnetic_field}
\end{equation}
The longitudinal component is obtained from the transverse spatial derivatives of the optical vector potential.
We approximate its transverse components by
\begin{equation}
\widetilde{\mathbf{A}}^{\mathrm{em}}_{\perp}
\simeq
-\frac{i}{\omega}
\widetilde{\mathbf{E}}_{\perp},
\label{eq:app_optical_vector_potential}
\end{equation}
consistent with the time dependence $e^{-i\omega t}$ and neglecting corrections involving temporal derivatives of the pulse envelope.
The longitudinal magnetic field is then
\begin{equation}
\begin{aligned}
\widetilde{B}_z
&=
\partial_x\widetilde{A}^{\mathrm{em}}_y
-
\partial_y\widetilde{A}^{\mathrm{em}}_x
\\
&\simeq
-\frac{i}{\omega}
\left(
\partial_x\widetilde{E}_y
-
\partial_y\widetilde{E}_x
\right).
\end{aligned}
\label{eq:app_longitudinal_magnetic_field}
\end{equation}
These derivatives retain both the radial amplitude variation and the azimuthal phase dependence of the LG mode and are evaluated by finite differences on the simulation mesh.
For multiple beams, the magnetic fields are coherently superposed, and the field entering the LLG equation is
\begin{equation}
\mathbf{B}_{\mathrm{opt}}(\mathbf{r},t)
=
\operatorname{Re}
\left[
\sum_j\widetilde{\mathbf{B}}_j(\mathbf{r},t)
\right].
\label{eq:app_total_optical_magnetic_field}
\end{equation}
In the implementation, electric fields are specified in $\mathrm{GV/m}$, distances in millimeters, and time in picoseconds, with $c\simeq0.3\,\mathrm{mm/ps}$.
The resulting magnetic-field values are directly in tesla.

%===============================================================================
\section{CNN architecture and training}
\label{app:cnn_architecture_training}
%===============================================================================

This appendix summarizes the architecture and training of the convolutional neural network (CNN)~\cite{LeCun1998Gradient, Goodfellow2016DeepLearning} used for pulse-shape optimization in Sec.~\ref{sec:pulse_shaping}.
A detailed explanation of the underlying network operations is provided in Appendix~\ref{app:cnn_fundamentals}.

The CNN takes the temporal envelope $A(t;\boldsymbol{\theta})$ and the pulse energy $U$ as inputs.
As illustrated in Fig.~\ref{fig:pulse_parameterization}(a), each envelope is parameterized by $20$ uniformly spaced control points, with $18$ adjustable interior amplitudes and two fixed zero-amplitude endpoints.
The interpolated envelope is sampled at $2000$ uniformly spaced times and reduced to $500$ input values by averaging successive groups of four samples.
The pulse energy $U$ is calculated from the original $2000$ envelope samples according to Eq.~\eqref{eq:ml_energy} and supplied separately to make the integrated driving strength directly available to the classifier.

\begin{figure*}[!t]
\centering
\includegraphics[width=0.9\textwidth]{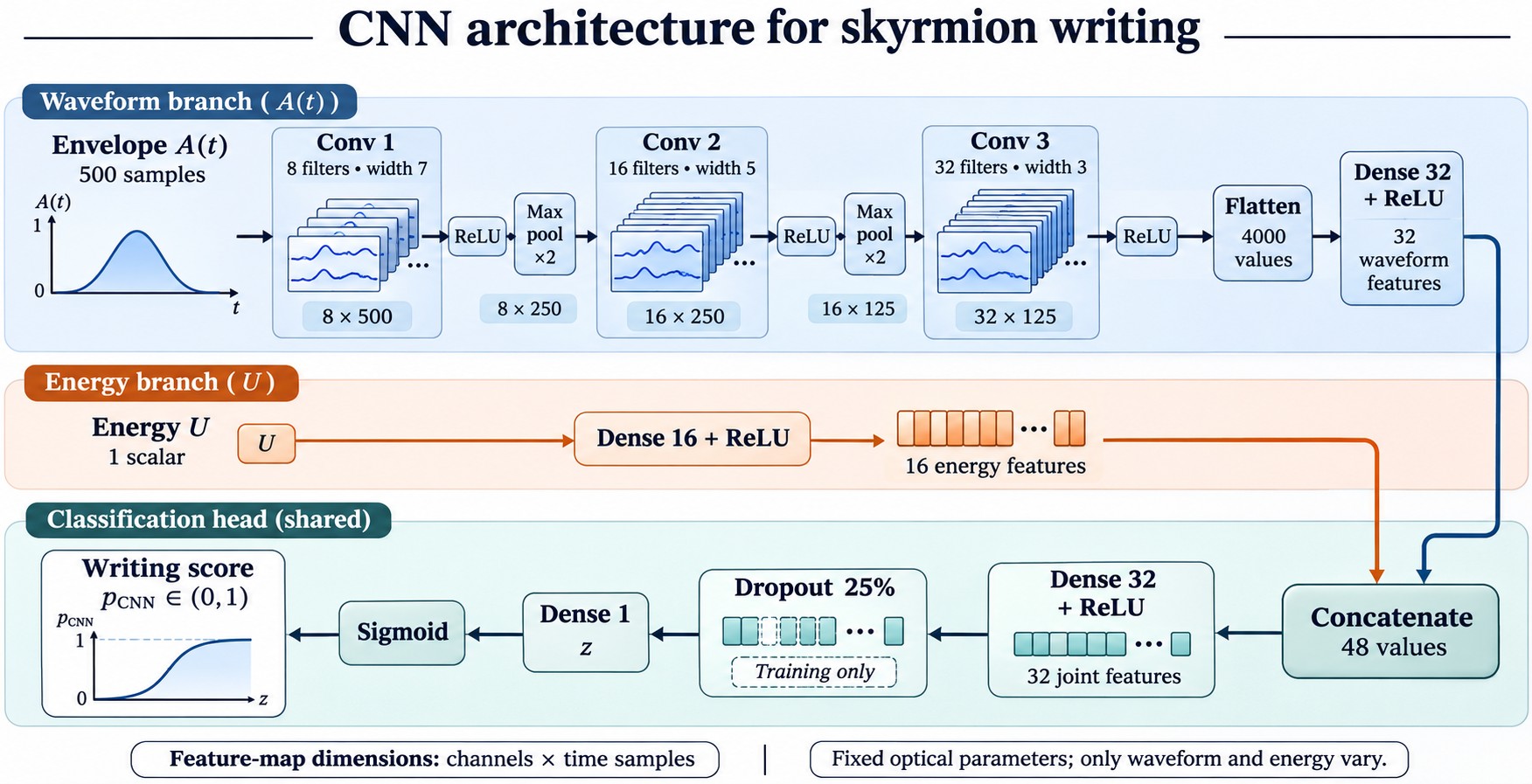}

\caption{
Architecture of the convolutional neural network for predicting skyrmion writing.
The waveform branch (blue) extracts temporal features from the pulse envelope, while the energy branch (orange) processes the integrated pulse energy.
Their outputs are combined in a shared classification stage to produce the success score $p_{\mathrm{CNN}}$.
Feature-map dimensions are given as the number of channels times the number of time samples.
Dropout is applied only during training.
This schematic was generated by the OpenAI Codex assistant.
}
\label{fig:cnn_architecture}
\end{figure*}

The network employs a two-branch architecture to account for the dependence of skyrmion formation on both the temporal distribution and the integrated energy of the driving field.
The waveform branch consists of three convolutional layers followed by a fully connected layer producing $32$ waveform features.
The energy branch maps the standardized pulse energy to $16$ features through a fully connected layer with nonlinear activation.
The outputs of both branches are concatenated and passed through a shared classification stage to obtain the writing score $p_{\mathrm{CNN}}$.
The complete architecture is illustrated in Fig.~\ref{fig:cnn_architecture}.

Training employs energy-dependent class weighting to compensate for the scarcity of successful writing pulses at low energies.
The training samples are divided into up to eight energy intervals containing approximately equal numbers of samples.
For an energy interval $b$ containing both successful and unsuccessful pulses, the preliminary weight assigned to pulse $i$ is
\begin{equation}
\widetilde{w}_i
=
\min\left(
20,\frac{N_b}{2N_{b,y_i}}
\right),
\label{eq:app_training_weights}
\end{equation}
where $N_b$ is the total number of training pulses in interval $b$ and $N_{b,y_i}$ counts those with label $y_i$ ($1$ for successful writing and $0$ for failure).
This weighting gives successful and unsuccessful pulses comparable influence at similar energies, while the upper bound limits the contribution of individual samples.
Intervals containing only one outcome receive unit weights.
The final weights $w_i$ used in Eq.~\eqref{eq:cnn_loss} are obtained by dividing each preliminary weight by the mean weight of the training samples,
\begin{equation}
w_i
=
\frac{\widetilde{w}_i}
{\displaystyle N_{\mathrm{train}}^{-1}
\sum_{j=1}^{N_{\mathrm{train}}}\widetilde{w}_j},
\label{eq:app_normalized_weights}
\end{equation}
where $N_{\mathrm{train}}$ is the total number of training samples.

Model selection maximizes the minimum of three validation metrics to maintain reliable recognition of both writing outcomes and high precision among predicted successes.
For validation, we classify a pulse as successful if $p_{\mathrm{CNN}}\geq0.5$ and unsuccessful otherwise, and define the validation score as
\begin{equation}
S_{\mathrm{val}}
=
\min\left(
R_{\mathrm{s}},
R_{\mathrm{f}},
P_{\mathrm{s}}
\right),
\label{eq:app_validation_score}
\end{equation}
where the recognition rates of successful and unsuccessful pulses, $R_{\mathrm{s}}$ and $R_{\mathrm{f}}$, and the precision of predicted successes, $P_{\mathrm{s}}$, are given by
\begin{equation}
R_{\mathrm{s}}
=
\frac{N_{\mathrm{TP}}}
{N_{\mathrm{TP}}+N_{\mathrm{FN}}},
\qquad
R_{\mathrm{f}}
=
\frac{N_{\mathrm{TN}}}
{N_{\mathrm{TN}}+N_{\mathrm{FP}}},
\qquad
P_{\mathrm{s}}
=
\frac{N_{\mathrm{TP}}}
{N_{\mathrm{TP}}+N_{\mathrm{FP}}}.
\label{eq:app_validation_metrics}
\end{equation}
Here, $N_{\mathrm{TP}}$ and $N_{\mathrm{TN}}$ are the numbers of correctly classified successful and unsuccessful pulses, respectively.
$N_{\mathrm{FN}}$ counts successful pulses incorrectly classified as failures, while $N_{\mathrm{FP}}$ counts unsuccessful pulses incorrectly classified as successes.
The actual writing outcomes are determined by LLG simulations.
The network coefficients corresponding to the highest validation score are retained for subsequent testing and pulse-shape optimization.

All input standardization parameters and sample weights are determined exclusively from the training subset to prevent information leakage from the validation and test subsets.
The final dataset contains $51\,025$ simulated pulses, of which $34\,539$ are used for training, $8635$ for validation, and $7851$ for testing.
For input standardization, a common mean and standard deviation are calculated over all waveform amplitudes in the training subset to preserve pulse-to-pulse amplitude differences, while the pulse energy is standardized separately.
The same standardization parameters are then applied to the validation and test subsets.
For sample weighting, both the energy-interval boundaries and the class counts entering Eq.~\eqref{eq:app_training_weights} are calculated from the training subset alone.
The validation subset is used for model selection, while the test subset is reserved exclusively for the final evaluation of the selected model.

We summarize here the implementation and training parameters of the CNN, with detailed definitions and explanations provided in Appendix~\ref{app:cnn_fundamentals} for readers unfamiliar with machine learning.
The CNN is implemented using the Deep Learning Toolbox in MATLAB R2025a~\cite{MathWorks2025DL} and trained using Adam~\cite{kingma2017adammethodstochasticoptimization} with a batch size of $64$, an initial learning rate of $10^{-3}$, and an $L_2$ regularization coefficient of $10^{-4}$.
Dropout with a probability of $0.25$ is applied to the shared fully connected layer during training~\cite{dropout}.
The learning rate is halved after every six consecutive epochs without improvement in $S_{\mathrm{val}}$, down to a minimum of $10^{-5}$.
Training is limited to $100$ epochs and stops earlier after twelve consecutive epochs without improvement, provided that at least fifteen epochs have been completed.

%===============================================================================
\section{Fundamentals of convolutional neural networks}
\label{app:cnn_fundamentals}
%===============================================================================

For readers unfamiliar with machine learning, this appendix provides a detailed explanation of the convolutional neural network (CNN) introduced in Sec.~\ref{sec:pulse_shaping} and summarized in Appendix~\ref{app:cnn_architecture_training}.
We describe how the network processes the pulse inputs and how its coefficients are determined during training.

After constructing the pulse envelope $A(t;\boldsymbol{\theta})$ and calculating its energy $U$, we preprocess these inputs to reduce the number of envelope samples and establish a common numerical scale for training.
Since the envelope is smoothly interpolated, neighboring samples contain closely related information.
We therefore average successive groups of four samples, reducing the number of envelope samples from $2000$ to $500$ and thereby lowering the computational cost of training.

The second step of input preprocessing is standardization, which shifts the training values to zero mean and rescales their standard deviation to unity.
This establishes a common numerical scale for training, reducing the sensitivity of weight updates to the original input magnitudes.
A single mean $\mu_A$ and standard deviation $\sigma_A$ are calculated from the envelope values of all training pulses, and each waveform value is transformed as $\widehat{A}=(A-\mu_A)/\sigma_A$.
The same transformation is applied to every pulse, preserving pulse-to-pulse amplitude differences up to a common scale factor.
The mean and standard deviation are determined exclusively from the training subset so that validation and test data do not influence the preprocessing parameters.
The energy input is standardized separately as $\widehat{U}=(U-\mu_U)/\sigma_U$, where $\mu_U$ and $\sigma_U$ are calculated from the training subset and applied unchanged to the validation and test subsets.

As illustrated in Fig.~\ref{fig:cnn_architecture}, the network consists of a waveform branch, an energy branch, and a final classification stage.
The waveform branch processes neighboring envelope samples and combines information from different times, retaining the temporal structure of the driving pulse.
The energy branch processes $U$ to provide information about the integrated energy of the field.
The outputs of the two branches are then combined, allowing the classification to account for both the temporal driving history and its energy.
The final stage converts this combined information into the success score $p_{\mathrm{CNN}}$.

The waveform branch uses three successive convolutional layers to learn which temporal features of the pulse envelope are associated with successful skyrmion writing.
The first two layers are each followed by a rectified linear unit (ReLU) and maximum pooling, while the third is followed by ReLU only.
ReLU introduces nonlinear responses, while pooling reduces the sequence length and the computational cost of subsequent layers.

To examine local waveform structure, each convolutional layer uses several filters, each consisting of adjustable weights and an offset.
A filter combines neighboring input values into a single response that measures a particular aspect of the local shape.
The first layer uses $8$ filters, each acting on $7$ neighboring envelope samples,
\begin{equation}
c_a(n)
=
b_a+\sum_{r=-3}^{3}K_a(r)\,\widehat{A}_{n+r},
\label{eq:app_temporal_convolution}
\end{equation}
where $n$ labels the sampled time, $a=1,\ldots,8$ labels the filter, $K_a(r)$ are its weights, and $b_a$ is its offset.
To examine the entire pulse, the seven-sample window is moved along the time sequence, and the weighted sum is repeated using the same coefficients at every position.
This sliding weighted-sum operation is the temporal convolution.
Reusing the coefficients limits the number of parameters that must be fitted, while producing a time-ordered response sequence that records where a local pattern occurs.
Zero padding at the boundaries preserves the sequence length, so the first layer produces $8$ response sequences, each containing $500$ values.
Each filter has its own coefficients to capture different aspects of the waveform.
For example, weights with opposite signs on earlier and later samples can respond to rising or falling portions of the envelope.
All weights and offsets are adjusted jointly during training to make these responses useful for distinguishing successful and unsuccessful writing pulses.

To represent the nonlinear dependence of the writing outcome on the pulse shape, ReLU is applied to each convolutional response,
\begin{equation}
r_a(n)=\max\left[0,c_a(n)\right].
\label{eq:app_relu}
\end{equation}
This operation retains positive responses and sets negative responses to zero.
The learned offset $b_a$ determines the threshold that the weighted input sum must exceed before the filter produces a nonzero output.
The resulting response therefore depends on both the strength of a local pattern and whether it exceeds this threshold.
This introduces a nonlinear selection of waveform features for the following layers to combine.
The sign of a response is determined by the filter coefficients, so different filters can produce positive responses to different patterns, including both rising and falling portions of the envelope.

Maximum pooling reduces the size of the response sequences while retaining strong local responses.
Neighboring responses are calculated from overlapping time windows and therefore often contain similar information.
To reduce this redundancy, each pair of consecutive values is replaced by its maximum,
\begin{equation}
P_a(m)
=
\max\left[
r_a(2m-1),r_a(2m)
\right],
\qquad m=1,\ldots,250.
\label{eq:app_max_pooling}
\end{equation}
The operation is applied independently to each of the $8$ response sequences, reducing their length from $500$ to $250$ entries.
Taking the maximum retains the stronger response within each pair, so a pronounced local feature remains available to subsequent layers.
This reduces the computational cost and provides a coarser temporal representation in which the next convolution can combine information over a longer interval of the original pulse.
The pooled entries remain ordered in time, preserving the sequence of waveform features at the reduced resolution.

To identify combinations of local waveform features over longer time intervals, the second convolutional layer operates on the $8$ pooled response sequences.
Each filter forms a weighted sum of $5$ consecutive entries from each sequence, combining $40$ input values into one new response at each position.
The $16$ filters with different coefficients are used, producing $16$ response sequences of length $250$.
Zero padding preserves the sequence length at the boundaries.
ReLU and pairwise maximum pooling are then applied again, reducing each sequence to $125$ entries.
The third convolutional layer processes these $16$ sequences using $32$ filters, each combining three consecutive entries from every input sequence.
It is followed by ReLU without further pooling.
These successive combinations allow the network to recognize relationships between local responses, such as a rise followed by a fall, while retaining their temporal positions at a coarser resolution.
At this stage, the waveform is represented by $32$ response sequences, each containing $125$ values.

The convolutional layers provide local waveform responses.
To use their temporal arrangement for predicting the writing outcome, these responses are next combined across the full pulse.
The $32$ response sequences, each containing $125$ entries, are first rearranged into a vector of $4000$ values.
This operation, called flattening, changes only the data layout and preserves the correspondence between each value, its feature type, and its temporal position.
The vector is then passed to a fully connected layer, where each output receives weighted contributions from all $4000$ entries.
To form a compact description of the full waveform, the layer computes $32$ such outputs, each followed by ReLU,
\begin{equation}
h_j
=
\max\left[
0,\,
\beta_j+
\sum_{a=1}^{32}\sum_{n=1}^{125}
W_{jan}\,r_a^{(3)}(n)
\right],
\qquad j=1,\ldots,32,
\label{eq:app_waveform_dense}
\end{equation}
where $r_a^{(3)}(n)$ is the response after the third convolution and ReLU, $W_{jan}$ are trainable weights, and $\beta_j$ is an adjustable offset.
The sum over $a$ combines different feature types, while the sum over $n$ combines their responses at different times.
A single output can therefore depend jointly on features appearing in the early and late portions of the pulse.
Because separate weights are assigned to different temporal positions, the same feature can contribute differently depending on when it occurs.
The resulting $32$ quantities are new combinations of the local responses and provide the waveform information used by the final classifier.
Their coefficients are fitted jointly with those of the convolutional layers.

The waveform description is complemented by an energy branch to make the integrated driving energy available to the final classifier.
For the fixed optical conditions considered here, this branch processes the standardized energy $\widehat{U}$ through a fully connected layer with $16$ outputs, followed by ReLU,
\begin{equation}
g_j
=
\max\left[0,v_j\widehat{U}+d_j\right],
\qquad j=1,\ldots,16,
\label{eq:app_energy_branch}
\end{equation}
where $v_j$ and $d_j$ are trainable coefficients.
The $16$ energy responses provide trainable functions of $U$ whose weighted combinations can represent a nonlinear dependence on pulse energy.
This gives the classifier greater flexibility to describe how the writing outcome depends on energy across the sampled range, without introducing additional independent physical variables.
The $16$ energy responses are joined with the $32$ waveform outputs to form a vector of $48$ values.

To learn how the writing outcome depends jointly on pulse shape and energy, the $48$ input values are passed to a fully connected layer with $32$ outputs.
Each output combines all $32$ waveform features and $16$ energy responses through a weighted sum, adds an adjustable offset, and applies ReLU.
The activation of each output therefore depends on the waveform and energy information together.
This allows a temporal feature to influence the prediction differently at different pulse energies, since the energy responses can change whether a particular combination produces a nonzero output.
The resulting $32$ joint responses, denoted by $q_j$, provide the information used for the final success prediction.

To reduce fitting to details specific to the training samples, dropout is applied to the $32$ joint responses during training~\cite{dropout}.
Each response $q_j$ is independently set to zero with probability $0.25$.
The retained responses are multiplied by $1/(1-0.25)$ so that each response has the same expected value as before dropout.
By making different responses temporarily unavailable, this procedure encourages the network to distribute useful information across multiple responses and reduces its reliance on particular combinations that may occur only in the training data.
Dropout is disabled during validation, testing, and pulse optimization, when all $32$ responses are used without random omission.

Finally, to obtain a single classification score from the combined waveform and energy information, the output layer forms a weighted sum of the $32$ joint responses.
This scalar is then mapped to the interval $(0,1)$ using the sigmoid function,
\begin{equation}
\begin{aligned}
z
&=
b_{\mathrm{out}}
+
\sum_{j=1}^{32}
w_j^{\mathrm{out}}\widetilde{q}_j,
\\
p_{\mathrm{CNN}}
&=
\frac{1}{1+e^{-z}},
\end{aligned}
\label{eq:app_classifier_output}
\end{equation}
where $w_j^{\mathrm{out}}$ and $b_{\mathrm{out}}$ are trainable coefficients.
Here, $\widetilde{q}_j$ denotes the response after dropout during training and equals $q_j$ during prediction.
The sigmoid provides a smooth transition between predicted failure and success, allowing the output to be fitted using the binary classification loss.
Positive values of $z$ give $p_{\mathrm{CNN}}>0.5$, while negative values give $p_{\mathrm{CNN}}<0.5$.
For classification assessment, a pulse is predicted to succeed when $p_{\mathrm{CNN}}\geq0.5$.

After describing how the CNN processes the pulse inputs and produces the classification score $p_{\mathrm{CNN}}$, we now discuss how the network is trained to predict
skyrmion writing.
Training determines the network coefficients by minimizing the discrepancy between the predicted scores and the simulation-derived labels.
This discrepancy is quantified by the weighted binary cross-entropy loss in Eq.~\eqref{eq:cnn_loss}, where the sample weights $w_i$ determine the relative contribution of individual pulses to the loss.

These weights are determined separately within energy intervals, as described in Appendix~\ref{app:cnn_architecture_training},
to give successful and unsuccessful pulses comparable influence on training at similar energies.
Although the final dataset contains approximately $40\%$ successful and $60\%$ unsuccessful pulses overall, successful examples can remain scarce in the low-energy region.
Without appropriate weighting, the contribution of these rare successful pulses to the loss could be overwhelmed by the more numerous unsuccessful pulses.
The weighting scheme defined in Eq.~\eqref{eq:app_training_weights} addresses this imbalance by assigning equal total weight $N_b/2$ to each class within an energy interval containing both outcomes, before the upper bound is applied.

In addition to the weighted classification loss, the training objective includes a quadratic penalty to discourage excessively large network coefficients and reduce overfitting.
The full training objective is therefore
\begin{equation}
\mathcal{L}_{\mathrm{train}}
=
\mathcal{L}
+
\frac{\lambda}{2}\sum_a C_a^2,
\qquad
\lambda=10^{-4},
\label{eq:app_regularized_loss}
\end{equation}
where $\mathcal{L}$ is the weighted binary cross-entropy loss defined in Eq.~\eqref{eq:cnn_loss}, and the sum runs over all trainable coefficients $C_a$ that multiply the inputs to the convolutional and fully connected layers.
The additive offsets are also adjusted during training but do not enter the sum.

To minimize the training objective in Eq.~\eqref{eq:app_regularized_loss}, the pulse waveforms and their simulation-derived labels remain fixed, while the coefficients $C_a$ and offsets of all convolutional and fully connected layers are adjusted jointly.
These adjustments are performed using Adam, an adaptive gradient method~\cite{kingma2017adammethodstochasticoptimization}.
For each update, a small group of training pulses, called a batch, is used to calculate the derivatives of $\mathcal{L}_{\mathrm{train}}$ with respect to all trainable coefficients and offsets.
These derivatives, collectively referred to as the gradient, indicate how each parameter should change to reduce the training objective.
Using batches allows frequent updates without processing the entire training subset at every step and limits the memory required for each update.
Adam combines gradients from successive batches to reduce fluctuations in the update direction and adjusts the update scale separately for each parameter.
The learning rate controls the overall magnitude of these adjustments.
The training samples are randomly reordered before each complete pass through the training subset, called an epoch, to reduce dependence on the order in which pulses are presented to the network.

After each epoch, we evaluate the network on the validation subset to determine whether improvements in fitting the training pulses also improve predictions for pulses that were not used to adjust the network parameters.
To construct the validation subset, we first set aside the test pulses identified in the dataset.
The remaining samples are randomly divided into training and validation subsets in an approximately $80{:}20$ ratio, with successful and unsuccessful pulses divided separately to preserve their relative populations.
During validation, the network parameters remain fixed.
Since model selection is based on the validation score $S_{\mathrm{val}}$ defined in Appendix~\ref{app:cnn_architecture_training}, a separate test subset is required to provide an independent assessment of the selected model.

The validation score $S_{\mathrm{val}}$ is designed to prevent good performance in one aspect of classification from compensating for poor performance in another.
Taking the minimum in Eq.~\eqref{eq:app_validation_score} therefore encourages reliable recognition of both writing outcomes while limiting false predictions of success.

When $S_{\mathrm{val}}$ stops improving, the learning rate is reduced to allow finer adjustments of the network parameters.
If further training fails to improve validation performance, training is terminated according to the early-stopping criterion specified in Appendix~\ref{app:cnn_architecture_training}.
The network parameters from the highest-scoring epoch are then restored for the final test evaluation.

Taken together, these operations enable the CNN to learn how the temporal structure and integrated energy of an optical pulse jointly determine the magnetic response.
In particular, the network can distinguish between pulses of similar energy that produce different writing outcomes.
This capability forms the basis of the CNN-assisted pulse-shape optimization described in Sec.~\ref{sec:pulse_shaping}, where the trained network guides the search for low-energy writing pulses and the final writing outcomes are verified by LLG simulations.

\end{document}